\documentclass[aps,pra,preprint,superscriptaddress,longbibliography]{revtex4-2}

\usepackage{amsmath}
\usepackage{amsthm}
\usepackage{amsfonts}
\usepackage{amssymb}
\usepackage{xcolor,graphicx}
\graphicspath{{./}{arXiv/}}
\usepackage{tikz}
\usepackage{color}
\usepackage[pdftex,colorlinks=true,linkcolor=blue,citecolor=blue,urlcolor=blue]{hyperref} 
\usepackage{array}
\usepackage{dsfont}

\begin{document}
	
	\title{Indefinite causal order in qubit--boson interactions}
	
	\author{{B.~M.} {Rodr\'iguez-Lara}}
	\email[e-mail: ]{blas.rodriguez@gmail.com}
	\affiliation{Universidad Polit\'ecnica Metropolitana de Hidalgo, Tolcayuca, Hidalgo 43860, Mexico.}
		
	\author{{L.~M.} {Procopio}} 
	\email[e-mail: ]{lorenzo.procopio@uni-paderborn.de}
	\affiliation{Department of Physics, Paderborn University, Warburger Str. 100, 33098, Paderborn, Germany}
	\affiliation{Institute for Photonic Quantum Systems (PhoQS), Paderborn University, Warburger Str. 100, 33098, Paderborn, Germany}
	
	\date{\today}
	
	\begin{abstract}
	Quantum switches coherently superpose different orders of quantum operations, but extending this capability to stationary light--matter systems without spatial routing is challenging.
	We propose a quantum-switch protocol that uses spectral selection to place the interactions of a stationary target qubit with two independent bosonic modes in indefinite causal order.
	A control-dependent shift of the target frequency selectively activates Jaynes--Cummings or anti--Jaynes--Cummings interactions with either mode.
	With the control in superposition, we apply both drives, flip the control, and reapply both drives to coherently superpose the two interaction orders.
	We develop two experimentally motivated implementations using dispersive coupling in circuit quantum electrodynamics and spin-dependent forces in trapped ions.
	The three complementary signatures are order-dependent target and boson populations, their incoherent averages after tracing out the control, and interference between the ordered outputs revealed by superposition-basis measurements.
	For an initially excited target and two empty modes, each nonzero population difference under order reversal equals in magnitude the product of the two single-pulse probabilities for adding a boson excitation.
	For an excited target and one excitation shared between the modes, control-only measurements after two resonant anti--Jaynes--Cummings interactions can reveal coherence between joint bosonic number states.
	Our results provide routes to implementing coherent control of interaction order and exploiting it to prepare and probe bosonic quantum states, opening opportunities to investigate indefinite causal order as a resource for quantum information processing.
	\end{abstract}

	\maketitle
	\newpage
	
	
	\section{Introduction}
	\label{sec:Sec1}
	
	Indefinite causal order allows coherent control of the order of quantum operations~\cite{Chiribella2013p022318,Wechs2021p030335}.
	In the first photonic realization of the quantum switch, a control qubit coherently selected which of two gates acted first, allowing the experiment to distinguish commuting from anticommuting gates with one use of each~\cite{Araujo2014p250402,Procopio2015p7913,Rozema2024p483}.
	Coherent control of causal order can reduce the number of gate queries in certain computations~\cite{Renner2022p230503} and the communication cost of distributed tasks~\cite{AllardGuerin2016p100502,Feix2015p052326}, with further applications in quantum metrology~\cite{Zhao2020p190503,Goldberg2023p033198} and quantum machine learning~\cite{Ma2024p052406}, and it can enhance information transmission through noisy channels~\cite{Ebler2018p120502,Procopio2019p1012,Procopio2020p012346,Procopio2021p219}, a capacity gain that for thermalizing channels consumes free energy associated with the coherence of the control~\cite{Liu2022p230604}.
	In a photonic quantum switch, a causal witness, a weighted sum of measured probabilities, lay outside the range attainable by mixtures of the two definite orders~\cite{Goswami2018p090503}.
	With an additional spacelike-separated observer and freely chosen measurement settings, definite causal order and relativistic causality impose a Bell-like bound on the observed correlations~\cite{VanDerLugt2023p5811}, which photonic experiments have violated~\cite{Richter2026p010354,Guo2026peaee2912,Qu2026peaee9271}.
	
	Beyond photonics, a superconducting cloud processor reproduced the cooling conditioned on the control outcome in a refrigeration protocol with indefinite causal order~\cite{Felce2020p070603,Felce2021p2107.12413}, and a nuclear-spin experiment tested the protocol by nuclear magnetic resonance~\cite{Nie2022p100603}.
	A superconducting-qubit experiment used a logical qubit to emulate communication through two noisy channels in a quantum switch and measured enhanced communication capacity~\cite{Yang2026p2611.40759}.
	
	The Jaynes--Cummings (JC) interaction exchanges an excitation between a qubit and a boson mode, while the anti--Jaynes--Cummings (aJC) interaction simultaneously creates or annihilates one qubit excitation and one mode excitation.
	For a trapped ion, sequential JC--aJC evolution can reverse the motion of vibrational wave packets and produce additional collapses and revivals~\cite{RodriguezLara2005p023811}.
	A trapped-ion experiment reversed an aJC evolution with a JC sequence or a shift of $\pi$ in the drive phase~\cite{Lv2017p043813}.
	Simultaneous JC--JC and JC--aJC couplings in the cross-cavity quantum Rabi model~\cite{HuertaAlderete2016p414001} allow simulations of para-Bose and para-Fermi oscillators~\cite{HuertaAlderete2017p013820,HuertaAlderete2017p043835,HuertaAlderete2018p11572}, as demonstrated with trapped ions~\cite{HuertaAlderete2025p41498,HuertaAlderete2025p054401}.
	In these sequential and simultaneous protocols involving JC and aJC dynamics, the applied drives determine the interaction order or coupling pattern.
	
	Placing these interactions in indefinite causal order requires that a control qubit, instead of the applied drives, determine which interaction acts first.
	In cavity quantum electrodynamics (QED), the path of an atom can play this role, and one theoretical proposal places an atom in a superposition of two paths, each through a different cavity~\cite{CastanosCervantes2024p3790}, while a second sends the two path components through both cavities in opposite orders, placing two JC interactions in indefinite causal order and predicting entanglement between initially empty cavity fields~\cite{CastanosCervantes2026p023295}.
	Realizing this geometry would require splitting an atomic wave packet, guiding its two components through both cavities, and coherently recombining them, whereas in circuit QED and trapped ions the target stays in place and applied drives switch its interactions with the modes.
	For such a stationary target, these proposals leave open how a control qubit can select coherently which mode interacts first.
	
	We propose a quantum switch in which a control qubit selects which of two independent boson modes interacts first with a stationary target qubit.
	Each control state shifts the target transition frequency to bring the drive for a different mode into resonance.
	In one pass we start both drives together, choosing a red-sideband JC or a blue-sideband aJC drive for each mode, and flipping the control before repeating the pass exchanges the resonant modes, producing the two causal orders that a control measurement resolves or recombines in Sec.~\ref{sec:Sec2}.
	For circuit QED, we derive the dispersive shift and the form of the flux-driven sideband couplings in Sec.~\ref{sec:Sec3}.
	For trapped ions, we propose sustaining the shift with a spin-dependent force during sideband driving in Sec.~\ref{sec:Sec4}.
	Using the circuit-QED sideband rates, we calculate in Sec.~\ref{sec:Sec5} the three control readouts for an excited target and two empty modes, finding that each nonzero change in target excitation probability or mean mode occupation under order reversal equals in magnitude the product of the two single-pulse probabilities for adding a boson excitation, while two aJC interactions leave this input unchanged in either order.
	For an excited target and one excitation shared between the modes, we show in Sec.~\ref{sec:Sec5} how two resonant aJC pulses allow us to detect coherence between the two joint number states by measuring the control alone.
	We conclude in Sec.~\ref{sec:Sec6} by summarizing our results and discussing possible applications of our protocol.
	
	\section{Indefinite causal order protocol}
	\label{sec:Sec2}
	
	We consider a control qubit $c$, a target qubit $q$, and two boson modes $a$ and $b$ with product Hilbert space,
	\begin{align}
		\mathcal{H} = \operatorname{span} \left\{ \left\lvert r_{c}, s_{q}, m_{a}, m_{b} \right\rangle ~ \middle\vert~ r_{c} \in \left\{ 0, 1 \right\}, s_{q} \in \left\{ g, e \right\}, m_{a}, m_{b} \in \mathbb{N}_{0} \right\},
	\end{align}
	where the control index $r_{c}$ and target index $s_{q}$ label the qubit basis states, and the occupation numbers $m_{a}$ and $m_{b}$ count excitations in the two modes.
	The separable input state,
	\begin{align}
		\left\lvert \psi \left( 0 \right) \right\rangle = \left( \cos \theta \, \left\lvert 0 \right\rangle_{c} + e^{i \phi} \sin \theta \, \left\lvert 1 \right\rangle_{c} \right) \left\lvert \psi_{0} \right\rangle_{q, a, b},
	\end{align}
	pairs a control superposition of mixing angle $\theta$ and relative phase $\phi$ with any pure target--mode state, including the number-state preparation $\lvert \psi_{0} \rangle_{q, a, b} = \lvert s_{q} \rangle_{q} \lvert m_{a} \rangle_{a} \lvert m_{b} \rangle_{b}$.
	A balanced control has $\theta = \pi / 4$, with equal probabilities for the two computational-basis outcomes at any preparation phase $\phi$.
	
\begin{figure}[t]
		\centering
		\includegraphics[scale=1]{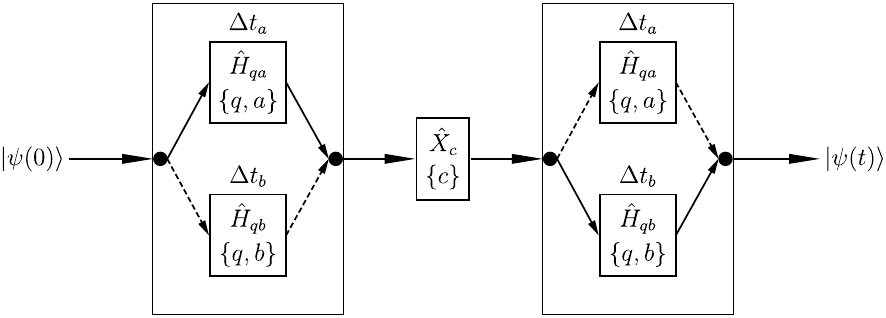}
		\caption{Two-pass indefinite causal-order protocol.
			In the first pass, control state $\lvert 0 \rangle_{c}$ selects mode $a$ for a duration $\Delta t_{a}$ and control state $\lvert 1 \rangle_{c}$ selects mode $b$ for a duration $\Delta t_{b}$.
			After the control flip, the same drives couple the target to the other mode for each initial control state, completing the $a$-first order $\mathcal{B}$ and the $b$-first order $\bar{\mathcal{B}}$.}
		\label{fig:Fig1}
	\end{figure}

	In each pass of Fig.~\ref{fig:Fig1}, we start both sideband drives together and keep the amplitude of each drive constant until we turn it off.
	These square pulses couple the target to mode $a$ for $\Delta t_{a}$ in control state $\lvert 0 \rangle_{c}$ and to mode $b$ for $\Delta t_{b}$ in control state $\lvert 1 \rangle_{c}$.
	Each pass ends when the longer pulse finishes.
	The single-pass propagator,
	\begin{align}
		\hat{C} = \hat{P}_{0}^{(c)} \otimes \hat{U}_{qa} \left( \Delta t_{a} \right) + \hat{P}_{1}^{(c)} \otimes \hat{U}_{qb} \left( \Delta t_{b} \right),
	\end{align}
	combines the control projectors $\hat{P}_{r}^{(c)} = \lvert r \rangle_{c} \langle r \rvert$ with the target--mode propagators $\hat{U}_{q \nu} (\Delta t_{\nu})$ for modes $\nu \in \{a, b\}$.
	We flip the control with the Pauli $x$ operator $\hat{X}_{c} = \hat{\sigma}_{x}^{(c)}$ and repeat the pass to implement the quantum switch~\cite{Chiribella2013p022318,Araujo2014p250402},
	\begin{align}
		\hat{C} \left( \hat{X}_{c} \otimes \hat{I}_{q, a, b} \right) \hat{C} = \left\lvert 1 \right\rangle_{c} \left\langle 0 \right\rvert \otimes \hat{U}_{\mathcal{B}} \left( t \right) + \left\lvert 0 \right\rangle_{c} \left\langle 1 \right\rvert \otimes \hat{U}_{\bar{\mathcal{B}}} \left( t \right),
	\end{align}
	where $t = \Delta t_{a} + \Delta t_{b}$ counts the time the target spends interacting with the two modes in either order, and the ordered propagators,
	\begin{align}
		\begin{aligned}
			\hat{U}_{\mathcal{B}} \left( t \right) =&~ \hat{U}_{qb} \left( \Delta t_{b} \right) \hat{U}_{qa} \left( \Delta t_{a} \right), \\
			\hat{U}_{\bar{\mathcal{B}}} \left( t \right) =&~ \hat{U}_{qa} \left( \Delta t_{a} \right) \hat{U}_{qb} \left( \Delta t_{b} \right),
		\end{aligned}
	\end{align}
	apply the same two target--mode operations in opposite orders, with mode $a$ first in order $\mathcal{B}$ and mode $b$ first in order $\bar{\mathcal{B}}$.
	For a control superposition, both amplitudes contribute to the joint output state,
	\begin{align}
		\left\lvert \psi \left( t \right) \right\rangle = \cos \theta \, \left\lvert 1 \right\rangle_{c} \, \hat{U}_{\mathcal{B}} \left( t \right) \left\lvert \psi_{0} \right\rangle_{q, a, b} + e^{i \phi} \sin \theta \, \left\lvert 0 \right\rangle_{c} \, \hat{U}_{\bar{\mathcal{B}}} \left( t \right) \left\lvert \psi_{0} \right\rangle_{q, a, b}.
	\end{align}
	
	Measuring the control in the computational basis selects one of the two ordered target--mode states,
	\begin{align}
		\begin{aligned}
			\left\lvert \psi_{\mathcal{B}} \left( t \right) \right\rangle_{q, a, b} =&~ \hat{U}_{\mathcal{B}} \left( t \right) \left\lvert \psi_{0} \right\rangle_{q, a, b}, \\
			\left\lvert \psi_{\bar{\mathcal{B}}} \left( t \right) \right\rangle_{q, a, b} =&~ \hat{U}_{\bar{\mathcal{B}}} \left( t \right) \left\lvert \psi_{0} \right\rangle_{q, a, b},
		\end{aligned}
	\end{align}
	with probability $\cos^{2} \theta$ for control outcome $1$ and $\sin^{2} \theta$ for outcome $0$.
	Tracing over the control produces the reduced target--mode state,
	\begin{align}
		\hat{\rho}_{q, a, b}^{(\mathrm{tr})} \left( t \right) = \cos^{2} \theta \, \hat{U}_{\mathcal{B}} \left( t \right) \hat{\rho}_{0} \hat{U}_{\mathcal{B}}^{\dagger} \left( t \right) + \sin^{2} \theta \, \hat{U}_{\bar{\mathcal{B}}} \left( t \right) \hat{\rho}_{0} \hat{U}_{\bar{\mathcal{B}}}^{\dagger} \left( t \right),
	\end{align}
	an incoherent mixture of the ordered outputs for the initial target--mode density operator $\hat{\rho}_{0} = \lvert \psi_{0} \rangle_{q, a, b} \langle \psi_{0} \rvert$.
	A control measurement with analysis phase $\varphi$ in the superposition basis,
	\begin{align}
		\left\lvert \pm_{\varphi} \right\rangle_{c} = \frac{1}{\sqrt{2}} \left( \left\lvert 0 \right\rangle_{c} \pm e^{i \varphi} \left\lvert 1 \right\rangle_{c} \right),
	\end{align}
	recombines the two orders in the unnormalized target--mode states,
	\begin{align}
		\left\lvert \tilde{\psi}_{\pm_{\varphi}} \left( t \right) \right\rangle_{q, a, b} = \frac{1}{\sqrt{2}} \left[ e^{i \phi} \sin \theta \, \hat{U}_{\bar{\mathcal{B}}} \left( t \right) \pm e^{- i \varphi} \cos \theta \, \hat{U}_{\mathcal{B}} \left( t \right) \right] \left\lvert \psi_{0} \right\rangle_{q, a, b},
	\end{align}
	whose squared norms are the two control outcome probabilities,
	\begin{align}
		p_{\pm_{\varphi}} \left( t \right) = \frac{1}{2} \left[ 1 \pm 2 \cos \theta \sin \theta \, \operatorname{Re} \left[ e^{- i \left( \phi + \varphi \right)} \mathcal{I}_{\mathcal{B}, \bar{\mathcal{B}}} \left( t \right) \right] \right],
	\end{align}
	where the causal-order overlap amplitude is the scalar product of the two ordered target--mode states,
	\begin{align}
		\begin{aligned}
			\mathcal{I}_{\mathcal{B}, \bar{\mathcal{B}}} \left( t \right) =&~ \left\langle \psi_{\bar{\mathcal{B}}} \left( t \right) \middle\vert \psi_{\mathcal{B}} \left( t \right) \right\rangle \\
			=&~ \left\langle \psi_{0} \right\rvert \hat{U}_{\bar{\mathcal{B}}}^{\dagger} \left( t \right) \hat{U}_{\mathcal{B}} \left( t \right) \left\lvert \psi_{0} \right\rangle .
		\end{aligned}
	\end{align}
	For a balanced control, the difference between the plus and minus outcome probabilities measures the real part of the overlap at $\phi + \varphi = 0$ and its imaginary part at $\phi + \varphi = \pi / 2$.
	At $\varphi = 0$, we omit the analysis phase from the subscripts of the control states $\lvert \pm \rangle_{c}$ and their outcome probabilities $p_{\pm}$.
	The modulus of the overlap vanishes when the two ordered outputs are orthogonal and can be distinguished perfectly, and equals one when the outputs differ at most by a global phase~\cite{Englert1996p2154}.
	For an outcome of nonzero probability, we calculate conditional target and mode observables in the normalized state $\lvert \tilde{\psi}_{\pm_{\varphi}} (t) \rangle / \sqrt{p_{\pm_{\varphi}} (t)}$.
	A causal-witness test of this implementation would require identifying each mode interaction as the same operation across the two passes~\cite{Oreshkov2019p206,Paunkovic2020p275} and measuring a combination of probabilities bounded for every mixture of definite orders~\cite{Goswami2018p090503}.
	
	For each boson mode $\nu \in \{a, b\}$, we express the laboratory-frame JC Hamiltonian in the Moore--Penrose normalized $\mathrm{su} (2)$ representation~\cite{RodriguezLara2026p2606.14982},
	\begin{align}
		\frac{1}{\hbar} \hat{H}_{\mathrm{JC}}^{(q\nu)} = \omega_{\nu} \left( \hat{N}_{\nu} - \frac{1}{2} \right) + \Delta_{\nu} \left( \hat{S}_{z}^{(\nu)} - \frac{1}{2} \hat{P}_{0}^{(\nu)} \right) + 2 \lambda_{\nu} \hat{N}_{\nu}^{\frac{1}{2}} \hat{S}_{x}^{(\nu)},
	\end{align}
	where the detuning $\Delta_{\nu} = \omega_{q} - \omega_{\nu}$ measures the difference between the target transition frequency $\omega_{q}$ and the mode frequency $\omega_{\nu}$.
	The exchange coupling $\lambda_{\nu}$ conserves the total excitation number, whose operator $\hat{N}_{\nu} = \hat{\nu}^{\dagger} \hat{\nu} + (1 + \hat{\sigma}_{z}^{(q)}) / 2$ includes the target Pauli $z$ operator $\hat{\sigma}_{z}^{(q)}$.
	The projector $\hat{P}_{0}^{(\nu)} = \lvert g, 0 \rangle_{q, \nu} \langle g, 0 \rvert$ selects the zero-excitation sector.
	The normalized spin generators,
	\begin{align}
		\begin{aligned}
			\hat{S}_{z}^{(\nu)} =&~ \frac{1}{2} \left( \hat{\sigma}_{z}^{(q)} + \hat{P}_{0}^{(\nu)} \right), \\
			\hat{S}_{x}^{(\nu)} =&~ \frac{1}{2} \hat{N}_{\nu, \mathrm{P}}^{- \frac{1}{2}} \left( \hat{\nu} \hat{\sigma}_{+}^{(q)} + \hat{\nu}^{\dagger} \hat{\sigma}_{-}^{(q)} \right), \\
			\hat{S}_{y}^{(\nu)} =&~ - \frac{i}{2} \hat{N}_{\nu, \mathrm{P}}^{- \frac{1}{2}} \left( \hat{\nu} \hat{\sigma}_{+}^{(q)} - \hat{\nu}^{\dagger} \hat{\sigma}_{-}^{(q)} \right),
		\end{aligned}
	\end{align}
	combine the mode annihilation and creation operators $\hat{\nu}$ and $\hat{\nu}^{\dagger}$ with the target raising and lowering operators $\hat{\sigma}_{+}^{(q)}$ and $\hat{\sigma}_{-}^{(q)}$.
	The Moore--Penrose inverse square root of the excitation number operator,
	\begin{align}
		\hat{N}_{\nu, \mathrm{P}}^{- \frac{1}{2}} = \sum_{N = 1}^{\infty} \frac{1}{\sqrt{N}} \hat{P}_{N}^{(\nu)},
	\end{align}
	multiplies each positive-excitation sector by $1 / \sqrt{N}$ through its projector $\hat{P}_{N}^{(\nu)}$ and annihilates the zero-excitation state $\lvert g, 0 \rangle_{q, \nu}$.
	This normalization cancels the $\sqrt{N}$ dependence of the exchange matrix element in each sector and keeps the spin generators well defined on the zero-excitation state~\cite{RodriguezLara2026p2606.14982}.
	The three generators annihilate this state and obey the spin commutation relations $[\hat{S}_{j}^{(\nu)}, \hat{S}_{k}^{(\nu)}] = i \sum_{l} \varepsilon_{jkl} \hat{S}_{l}^{(\nu)}$ on the full target--mode space, with Cartesian indices $j, k, l \in \{x, y, z\}$ and Levi-Civita symbol $\varepsilon_{jkl}$.
	Conservation of the total excitation operator $\hat{N}_{\nu}$ decomposes the qubit--boson Hilbert space into two-dimensional excitation doublets $\mathcal{H}_{N} = \operatorname{span}\{\lvert e, N - 1 \rangle, \lvert g, N \rangle\}$ for $N \geq 1$ and the one-dimensional zero-excitation sector $\mathcal{H}_{0} = \operatorname{span}\{\lvert g, 0 \rangle\}$.
	Within each doublet, the normalized operators $\hat{S}_{x}^{(\nu)}$ and $\hat{S}_{z}^{(\nu)}$ act as spin-$1 / 2$ generators, and the JC Hamiltonian generates a rotation with generalized Rabi frequency,
	\begin{align}
		\Omega_{\nu, N} = \sqrt{ \Delta_{\nu}^{2} + 4 \lambda_{\nu}^{2} N}, \qquad N \geq 1,
	\end{align}
	where the square root of the excitation number operator accounts for the exchange matrix element $\hbar \lambda_{\nu} \sqrt{N}$ in the doublet.
	
	Our normalized $\mathrm{su}(2)$ formalism produces a closed-form JC evolution operator, 
	\begin{align}
		\begin{aligned}
			\hat{U}_{\mathrm{JC}}^{(q\nu)}(\Delta t_{\nu}) =&~ e^{ - i \omega_{\nu} \left( \hat{N}_{\nu} - \frac{1}{2} \right) \Delta t_{\nu}} \left[ e^{i \frac{1}{2}  \Delta_{\nu} \Delta t_{\nu} } \hat{P}_{0}^{(\nu)} + \left( \hat{I}_{q,\nu} - \hat{P}_{0}^{(\nu)} \right) \cos \left( \frac{\hat{\Omega}_{\nu} \Delta t_{\nu}}{2} \right) \right. \\
			&~\left. - 2 i \hat{\Omega}_{\nu,\mathrm{P}}^{-1} \sin \left( \frac{\hat{\Omega}_{\nu} \Delta t_{\nu}}{2} \right) \left( \Delta_{\nu} \hat{S}_{z}^{(\nu)} + 2 \lambda_{\nu} \hat{N}_{\nu}^{\frac{1}{2}} \hat{S}_{x}^{(\nu)} \right)
			\right],
		\end{aligned}
	\end{align}
	with Rabi frequency operator $\hat{\Omega}_{\nu}$ and Moore--Penrose inverse $\hat{\Omega}_{\nu,\mathrm{P}}^{-1}$,
	\begin{align}
		\begin{aligned}
			\hat{\Omega}_{\nu} =&~ \sqrt{\Delta_{\nu}^{2}\left( \hat{I}_{q,\nu}-\hat{P}_{0}^{(\nu)} \right)+4\lambda_{\nu}^{2}\hat{N}_{\nu}}, \\
			\hat{\Omega}_{\nu,\mathrm{P}}^{-1} =&~ \sum_{\substack{N\geq 1 \\ \Omega_{\nu,N}>0}}\frac{1}{\Omega_{\nu,N}}\hat{P}_{N}^{(\nu)},
		\end{aligned}
	\end{align}
	where the frequency operator has eigenvalue $\Omega_{\nu,N}$ on each positive-excitation doublet and both operators vanish on $\lvert g,0\rangle_{q,\nu}$.
	The state $\lvert g,0\rangle_{q,\nu}$ is dynamically uncoupled and acquires only its free-evolution phase $e^{i\omega_{q}\Delta t_{\nu}/2}$ from its energy $-\hbar\omega_{q}/2$.
	
	We obtain the aJC propagator by rotating the target spin through $\pi$ about its $y$ axis,
	\begin{align}
		\hat{U}_{\mathrm{aJC}}^{(q\nu)} \left( \Delta t_{\nu} \right) = \hat{R}_{y}^{(q)\dagger} \hat{U}_{\mathrm{JC}}^{(q\nu)} \left( \Delta t_{\nu} \right) \hat{R}_{y}^{(q)},
	\end{align}
	where the rotation operator and its action on the target Pauli operators and the excitation number operator,
	\begin{align}
		\begin{aligned}
			\hat{R}_{y}^{(q)} =&~ e^{- i \frac{\pi}{2} \hat{\sigma}_{y}^{(q)}}, \\
			\hat{R}_{y}^{(q)\dagger} \hat{\sigma}_{z}^{(q)} \hat{R}_{y}^{(q)} =&~ - \hat{\sigma}_{z}^{(q)}, \\
			\hat{R}_{y}^{(q)\dagger} \hat{\sigma}_{\pm}^{(q)} \hat{R}_{y}^{(q)} =&~ - \hat{\sigma}_{ \mp}^{(q)}, \\
			\hat{R}_{y}^{(q)\dagger} \hat{N}_{\nu} \hat{R}_{y}^{(q)} =&~ \hat{\nu}^{\dagger} \hat{\nu} + \frac{1}{2} \left( 1 - \hat{\sigma}_{z}^{(q)} \right),
		\end{aligned}
	\end{align}
	identify the uncoupled aJC state $\lvert e, 0 \rangle_{q, \nu}$ as the image of the uncoupled JC state $\lvert g, 0 \rangle_{q, \nu}$ up to a phase.
	The first JC doublet couples $\lvert e, 0 \rangle_{q,\nu}$ to $\lvert g, 1 \rangle_{q,\nu}$, and the first aJC doublet couples $\lvert g, 0 \rangle_{q,\nu}$ to $\lvert e, 1 \rangle_{q,\nu}$.
	The rotation reverses both the bare target frequency and the exchange coefficient.
	On either platform, an external field drives the joint transition at the absolute difference (red sideband) or sum (blue sideband) of the target and mode frequencies~\cite{Beaudoin2012p022305,Leibfried2003p281}.
	In a frame rotating with this drive, we remove the free evolution and replace the bare detuning $\Delta_{\nu}$ and coupling $\lambda_{\nu}$ in the doublet dynamics by the residual sideband detuning $\delta$ and effective sideband rate $g$.
	For sideband $s \in \{ \mathrm{JC}, \mathrm{aJC} \}$ of mode $\nu$ in control state $r$, the residual detuning $\delta_{\nu, s}^{(r)}$ and the effective sideband rate determine the rotation of each doublet.
	We use the circuit-QED rate $g_{\nu, s}^{(\mathrm{eff})}$ or the trapped-ion rate $\lambda_{\nu, s}^{(\mathrm{eff})}$ for the selected sideband.
	Conjugating the red-sideband generator with parameters $- \delta$ and $- g$ produces the blue-sideband generator with parameters $\delta$ and $g$, and a shift of $\pi$ in the sideband drive phase reverses the coupling sign.
	
	We choose the target--mode propagator independently for each mode,
	\begin{align}
		\hat{U}_{q \nu} \left( \Delta t_{\nu} \right) \in \left\{ \hat{U}_{\mathrm{JC}}^{(q\nu)} \left( \Delta t_{\nu} \right), \hat{U}_{\mathrm{aJC}}^{(q\nu)} \left( \Delta t_{\nu} \right) \right\}, \qquad \nu \in \left\{ a, b \right\},
	\end{align}
	allowing four interaction classes, JC--JC, JC--aJC, aJC--JC, and aJC--aJC, with the interaction on mode $a$ named first.
	
	\section{Circuit-QED proposal}
	\label{sec:Sec3}
	
\begin{figure}[!htbp]
		\centering
		\includegraphics[scale=1]{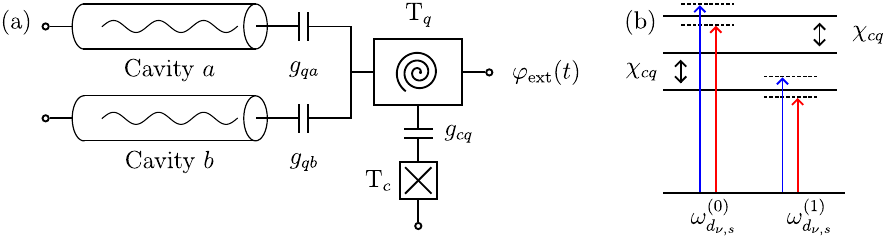}
		\caption{Circuit-QED proposal.
			(a)~Two microwave cavities with high quality factors provide modes $a$ and $b$ and couple capacitively to the target element $\mathrm{T}_{q}$ at rates $g_{qa}$ and $g_{qb}$.
			The control transmon $\mathrm{T}_{c}$ couples to the target at rate $g_{cq}$ and the oscillating flux $\varphi_{\mathrm{ext}}(t)$ supplies the pump.
			(b)~The dispersive shift $\chi_{cq}$ moves the target resonance to $\omega_{q}^{(0)} = \omega_{q} + \chi_{cq}$ in control state $0$ and $\omega_{q}^{(1)} = \omega_{q} - \chi_{cq}$ in control state $1$.
			For mode $\nu$ and control state $r$, the arrows mark the pump frequencies $\omega_{d_{\nu, s}}^{(r)}$ for the JC sideband in red and the aJC sideband in blue.}
		\label{fig:Fig2}
	\end{figure}

	In circuit QED, dispersive coupling between two superconducting qubits shifts the target frequency with the control state~\cite{Blais2004p062320,Koch2007p042319,Blais2021p025005}.
	A superconducting quantum router uses a longitudinal $ZZ$ coupling and two controlled-iSWAP gates to direct an excitation to the output specified by a quantum address~\cite{Miao2025p040335}, while our control qubit selects which target--cavity interaction acts first.
	We encode the control qubit $c$ in a fixed-frequency weakly anharmonic transmon $\mathrm{T}_{c}$, the target qubit $q$ in a flux-pumped nonlinear transmon-like element $\mathrm{T}_{q}$, and the boson modes $a$ and $b$ in two high-quality-factor microwave cavities in Fig.~\ref{fig:Fig2}(a).
	The target element is a superconducting nonlinear asymmetric inductive element (SNAIL) or an asymmetric transmon coupler~\cite{Frattini2017p222603,Sivak2019p054060}.
	In three-wave mixing, an oscillating magnetic flux acts as the pump, driving excitation exchange at the difference between the target and cavity frequencies or pair creation and annihilation at their sum~\cite{Frattini2017p222603,Beaudoin2012p022305}.
	
	The driven circuit Hamiltonian,
	\begin{align}
		\hat{H} \left( t \right) = \hat{H}_{\mathrm{cav}} + \hat{H}_{\mathrm{T}_{c}} + \hat{H}_{\mathrm{T}_{q}} + \hat{H}_{\mathrm{int}} + \hat{H}_{\mathrm{p}} \left( t \right),
	\end{align}
	contains the cavity and circuit energies and their capacitive couplings,
	\begin{align}
		\begin{aligned}
			\hat{H}_{\mathrm{cav}} =&~ \hbar \omega_{a} \hat{a}^{\dagger} \hat{a} + \hbar \omega_{b} \hat{b}^{\dagger} \hat{b}, \\
			\hat{H}_{\mathrm{T}_{c}} =&~ 4 E_{C_{c}} \hat{n}_{c}^{2} - E_{J_{c}} \cos \hat{\varphi}_{c}, \\
			\hat{H}_{\mathrm{T}_{q}} =&~ 4 E_{C_{q}} \hat{n}_{q}^{2} - \alpha_{S} E_{J_{q}} \cos \hat{\varphi}_{q} - N_{S} E_{J_{q}} \cos \left( \frac{\varphi_{\mathrm{ext}}^{(0)} - \hat{\varphi}_{q}}{N_{S}} \right), \\
			\hat{H}_{\mathrm{int}} =&~ \hbar g_{qa}^{(0)} \hat{n}_{q} \left( \hat{a} + \hat{a}^{\dagger} \right) + \hbar g_{qb}^{(0)} \hat{n}_{q} \left( \hat{b} + \hat{b}^{\dagger} \right) + \hbar g_{cq}^{(0)} \hat{n}_{c} \hat{n}_{q}.
		\end{aligned}
	\end{align}
	The charging energies $E_{C_{j}}$ and Josephson energies $E_{J_{j}}$ refer to circuit elements $j \in \{c, q\}$ with phase operators $\hat{\varphi}_{j}$ and conjugate Cooper-pair number operators $\hat{n}_{j}$.
	The target array contains $N_{S}$ identical junctions, and the ratio $\alpha_{S}$ compares the Josephson energy of the smaller junction to that of one array junction.
	The bare rates $g_{qa}^{(0)}$ and $g_{qb}^{(0)}$ describe the capacitive coupling of each cavity to the target, and the rate $g_{cq}^{(0)}$ describes the coupling between the two circuit elements.
	We generate the pump Hamiltonian $\hat{H}_{\mathrm{p}} (t)$ by modulating the reduced external flux,
	\begin{align}
		\varphi_{\mathrm{ext}} \left( t \right) = \varphi_{\mathrm{ext}}^{(0)} + \sum_{\nu, s} \delta \varphi_{\nu, s} \cos \left( \omega_{d_{\nu, s}} t + \phi_{\nu, s} \right),
	\end{align}
	where each tone has amplitude $\delta \varphi_{\nu, s}$, frequency $\omega_{d_{\nu, s}}$, and phase $\phi_{\nu, s}$ about the static bias $\varphi_{\mathrm{ext}}^{(0)}$.
	To first order in the pump amplitudes, the flux modulation contributes the drive Hamiltonian,
	\begin{align}
		\hat{H}_{\mathrm{p}} \left( t \right) = E_{J_{q}} \sum_{\nu, s} \delta \varphi_{\nu, s} \cos \left( \omega_{d_{\nu, s}} t + \phi_{\nu, s} \right) \sin \left( \frac{\varphi_{\mathrm{ext}}^{(0)} - \hat{\varphi}_{q}}{N_{S}} \right),
	\end{align}
	where we absorb the overall sign into the pump phases.
	
	At the static bias, we introduce the target phase fluctuation about the local minimum $\varphi_{0}$ and the equilibrium phase across each array junction,
	\begin{align}
		\begin{aligned}
			\hat{\varphi}_{q} =&~ \varphi_{0} + \delta \hat{\varphi}_{q}, \\
			\Theta_{0} =&~ \frac{\varphi_{\mathrm{ext}}^{(0)} - \varphi_{0}}{N_{S}},
		\end{aligned}
	\end{align}
	to expand the static Josephson potential and the flux derivative that couples to the pump,
	\begin{align}
		\begin{aligned}
			- \alpha_{S} E_{J_{q}} \cos \hat{\varphi}_{q} - N_{S} E_{J_{q}} \cos \left( \frac{\varphi_{\mathrm{ext}}^{(0)} - \hat{\varphi}_{q}}{N_{S}} \right) =&~ U_{0} + c_{1} \delta \hat{\varphi}_{q} + \frac{1}{2} c_{2} \delta \hat{\varphi}_{q}^{2} + \frac{1}{6} c_{3} \delta \hat{\varphi}_{q}^{3} \\
			&~ {} + \frac{1}{24} c_{4} \delta \hat{\varphi}_{q}^{4} + \cdots, \\
			E_{J_{q}} \sin \left( \frac{\varphi_{\mathrm{ext}}^{(0)} - \hat{\varphi}_{q}}{N_{S}} \right) =&~ p_{0} + p_{1} \delta \hat{\varphi}_{q} + \frac{1}{2} p_{2} \delta \hat{\varphi}_{q}^{2} + \cdots,
		\end{aligned}
	\end{align}
	where the equilibrium values $U_{0}$ and $p_{0}$ contribute only a common phase to the evolution.
	Differentiating both functions with respect to the target phase at the static minimum determines the expansion coefficients,
	\begin{align}
		\begin{aligned}
			c_{1} =&~ \alpha_{S} E_{J_{q}} \sin \varphi_{0} - E_{J_{q}} \sin \Theta_{0}, \\
			c_{2} =&~ \alpha_{S} E_{J_{q}} \cos \varphi_{0} + \frac{E_{J_{q}}}{N_{S}} \cos \Theta_{0}, \\
			c_{3} =&~ - \alpha_{S} E_{J_{q}} \sin \varphi_{0} + \frac{E_{J_{q}}}{N_{S}^{2}} \sin \Theta_{0}, \\
			c_{4} =&~ - \alpha_{S} E_{J_{q}} \cos \varphi_{0} - \frac{E_{J_{q}}}{N_{S}^{3}} \cos \Theta_{0}, \\
			p_{1} =&~ - \frac{E_{J_{q}}}{N_{S}} \cos \Theta_{0}, \\
			p_{2} =&~ - \frac{E_{J_{q}}}{N_{S}^{2}} \sin \Theta_{0}.
		\end{aligned}
	\end{align}
	At a stable minimum, the linear coefficient vanishes, imposing the equilibrium condition $\alpha_{S} \sin \varphi_{0} = \sin \Theta_{0}$, and the curvature $c_{2}$ is positive.
	At biases with $\sin \Theta_{0} = 0$, both the static cubic coefficient $c_{3}$ and the quadratic pump coefficient $p_{2}$ vanish.
	We choose a bias with $\sin \Theta_{0} \ne 0$ to retain the quadratic pump term that drives three-wave sideband mixing~\cite{Frattini2017p222603,Sivak2019p054060}.
	
	We express the phase fluctuation and its conjugate Cooper-pair number in terms of the harmonic annihilation operator $\hat{d}_{q}$,
	\begin{align}
		\begin{aligned}
			\delta \hat{\varphi}_{q} =&~ \varphi_{q, \mathrm{zpf}} \left( \hat{d}_{q} + \hat{d}_{q}^{\dagger} \right), \\
			\hat{n}_{q} =&~ i n_{q, \mathrm{zpf}} \left( \hat{d}_{q}^{\dagger} - \hat{d}_{q} \right),
		\end{aligned}
	\end{align}
	with phase and charge zero-point amplitudes
	\begin{align}
		\begin{aligned}
			\varphi_{q, \mathrm{zpf}} =&~ \left( \frac{2 E_{C_{q}}}{c_{2}} \right)^{\frac{1}{4}}, \\
			n_{q, \mathrm{zpf}} =&~ \left( \frac{c_{2}}{32 E_{C_{q}}} \right)^{\frac{1}{4}}.
		\end{aligned}
	\end{align}
	
	The quadratic part of the potential determines the harmonic target frequency,
	\begin{align}
		\omega_{q} \simeq \frac{\sqrt{8 E_{C_{q}} c_{2}}}{\hbar},
	\end{align}
	while the cubic and quartic terms generate the target anharmonicity and higher-order dressing.
	For the weakly anharmonic control transmon, the control transition frequency and anharmonicity,
	\begin{align}
		\begin{aligned}
			\omega_{c} \simeq&~ \frac{\sqrt{8 E_{C_{c}} E_{J_{c}}} - E_{C_{c}}}{\hbar}, \\
			\alpha_{c} \simeq&~ - \frac{E_{C_{c}}}{\hbar},
		\end{aligned}
	\end{align}
	depend on the Josephson and charging energies, while in the two-level reduction of the target we use the effective anharmonicity $\alpha_{q}$ of the SNAIL potential.
	
	We retain the higher levels of the weakly anharmonic elements when we calculate the dispersive shift.
	Within the computational subspace we absorb the charge phases into the drive phases and effective couplings and project each charge operator onto the corresponding qubit,
	\begin{align}
		\hat{n}_{j} \rightarrow \frac{1}{i} n_{j, 01} \left( \hat{\sigma}_{+}^{(j)} - \hat{\sigma}_{-}^{(j)} \right) \sim - n_{j, \mathrm{zpf}} \hat{\sigma}_{y}^{(j)}, \qquad j \in \left\{ c, q \right\},
	\end{align}
	where the charge matrix element $\langle g \rvert \hat{n}_{j} \lvert e \rangle = i n_{j, 01}$ has amplitude $n_{j, 01} \simeq - n_{j, \mathrm{zpf}}$ in our oscillator phase convention and the projected charge acts along the Pauli $y$ direction.
	The quadratic pump operator,
	\begin{align}
		\delta \hat{\varphi}_{q}^{2} = \varphi_{q, \mathrm{zpf}}^{2} \left( \hat{d}_{q}^{2} + \hat{d}_{q}^{\dagger 2} + 2 \hat{d}_{q}^{\dagger} \hat{d}_{q} + 1 \right),
	\end{align}
	drives sideband transitions because the capacitive coupling mixes bare target and cavity states.
	Projecting onto the two lowest levels of each qubit separates the free, capacitive, and pump Hamiltonians,
	\begin{align}
		\begin{aligned}
			\hat{H}_{0}^{(\mathrm{qb})} =&~ \hbar \omega_{a} \hat{a}^{\dagger} \hat{a} + \hbar \omega_{b} \hat{b}^{\dagger} \hat{b} + \frac{1}{2} \hbar \omega_{c} \hat{\sigma}_{z}^{(c)} + \frac{1}{2} \hbar \omega_{q} \hat{\sigma}_{z}^{(q)}, \\
			\hat{H}_{\mathrm{int}}^{(\mathrm{qb})} =&~ \hbar g_{qa} \hat{\sigma}_{y}^{(q)} \left( \hat{a} + \hat{a}^{\dagger} \right) + \hbar g_{qb} \hat{\sigma}_{y}^{(q)} \left( \hat{b} + \hat{b}^{\dagger} \right) + \hbar g_{cq} \hat{\sigma}_{y}^{(c)} \hat{\sigma}_{y}^{(q)}, \\
			\hat{H}_{\mathrm{p}}^{(\mathrm{qb})} \left( t \right) =&~ \hbar \sum_{\nu, s} \cos \left( \omega_{d_{\nu, s}} t + \phi_{\nu, s} \right) \left[ \varepsilon_{\nu, s}^{(1)} \hat{\sigma}_{x}^{(q)} + \varepsilon_{\nu, s}^{(2)} \hat{\sigma}_{z}^{(q)} \right] + \cdots,
		\end{aligned}
	\end{align}
	with Pauli $x$ drive and Pauli $z$ modulation on the target.
	The projected target--cavity coupling is $g_{q \nu} = g_{q \nu}^{(0)} n_{q, \mathrm{zpf}}$ and the projected control--target coupling is $g_{cq} = g_{cq}^{(0)} n_{c, \mathrm{zpf}} n_{q, \mathrm{zpf}}$.
	The linear and quadratic pump coefficients determine the bare drive amplitudes,
	\begin{align}
		\begin{aligned}
			\varepsilon_{\nu, s}^{(1)} \sim&~ \frac{\delta \varphi_{\nu, s} p_{1} \varphi_{q, \mathrm{zpf}}}{\hbar}, \\
			\varepsilon_{\nu, s}^{(2)} \sim&~ \frac{\delta \varphi_{\nu, s} p_{2} \varphi_{q, \mathrm{zpf}}^{2}}{2 \hbar},
		\end{aligned}
	\end{align}
	while the pump matrix elements between eigenstates of the coupled target and cavity determine the effective sideband rates~\cite{Beaudoin2012p022305}.
	
	We operate the control and target in the dispersive regime,
	\begin{align}
		\begin{aligned}
			g_{cq} \ll&~ \left\lvert \Delta_{cq} \right\rvert, \\
			\Delta_{cq} =&~ \omega_{c} - \omega_{q},
		\end{aligned}
	\end{align}
	where the detuning between the qubits suppresses resonant excitation exchange.
	We eliminate the transverse exchange in the multilevel Hamiltonian before projecting the energy shifts onto the qubit subspace~\cite{Blais2021p025005}.
	In the weakly anharmonic two-transmon setting, the virtual transitions from $\lvert 1, 1 \rangle$ to $\lvert 0, 2 \rangle$ and $\lvert 2, 0 \rangle$ contribute to the cross-Kerr coefficient
	\begin{align}
		\chi_{cq} \simeq g_{cq}^{2} \left[ \frac{1}{\Delta_{cq} - \alpha_{q}} - \frac{1}{\Delta_{cq} + \alpha_{c}} \right],
	\end{align}
	where the one-excitation exchange rate $g_{cq}$ determines the virtual matrix elements of magnitude $\sqrt{2} \hbar \lvert g_{cq} \rvert$.
	Perturbation theory requires the corresponding exchange rate to be small compared with the detuning magnitudes $\lvert \Delta_{cq} - \alpha_{q} \rvert$ and $\lvert \Delta_{cq} + \alpha_{c} \rvert$.
	The one-excitation energy shifts cancel in the combination $2 \hbar \chi_{cq} = E_{11} - E_{10} - E_{01} + E_{00}$ of dressed energies labeled by their bare oscillator occupations.
	The cross-Kerr coefficient vanishes in the harmonic limit $\alpha_{c}, \alpha_{q} \rightarrow 0$.
	The longitudinal interaction couples the target frequency to the control spin,
	\begin{align}
		\begin{aligned}
			\hat{H}_{cq}^{(\mathrm{disp})} =&~ \frac{1}{2} \hbar \chi_{cq} \hat{\sigma}_{z}^{(c)} \hat{\sigma}_{z}^{(q)}, \\
			\omega_{q}^{(\mathrm{eff})} =&~ \omega_{q} + \chi_{cq} \hat{\sigma}_{z}^{(c)}.
		\end{aligned}
	\end{align}
	The target resonances in Fig.~\ref{fig:Fig2}(b),
	\begin{align}
		\begin{aligned}
			\omega_{q}^{(0)} =&~ \omega_{q} + \chi_{cq}, \\
			\omega_{q}^{(1)} =&~ \omega_{q} - \chi_{cq},
		\end{aligned}
	\end{align}
	are separated by $2 \lvert \chi_{cq} \rvert$ because the control Pauli $z$ operator has eigenvalue $+ 1$ on $\lvert 0 \rangle_{c}$ and $- 1$ on $\lvert 1 \rangle_{c}$.
	
	For cavity mode $\nu$ and control state $r$, we drive the red sideband near the difference frequency and the blue sideband near the sum frequency,
	\begin{align}
		\begin{aligned}
			\omega_{d_{\nu, \mathrm{JC}}}^{(r)} \simeq&~ \left\lvert \omega_{\nu} - \omega_{q}^{(r)} \right\rvert, \\
			\omega_{d_{\nu, \mathrm{aJC}}}^{(r)} \simeq&~ \omega_{\nu} + \omega_{q}^{(r)}.
		\end{aligned}
	\end{align}
	In the frame rotating at the target and cavity frequencies, the resonant red sideband exchanges an excitation, while the blue sideband creates or annihilates a pair,
	\begin{align}
		\begin{aligned}
			\hat{H}_{\nu, \mathrm{red}}^{(r)} =&~ \hbar g_{\nu, \mathrm{JC}}^{(\mathrm{eff})} \left( e^{i \phi_{\nu, \mathrm{JC}}} \hat{\nu} \hat{\sigma}_{+}^{(q)} + e^{- i \phi_{\nu, \mathrm{JC}}} \hat{\nu}^{\dagger} \hat{\sigma}_{-}^{(q)} \right), \\
			\hat{H}_{\nu, \mathrm{blue}}^{(r)} =&~ \hbar g_{\nu, \mathrm{aJC}}^{(\mathrm{eff})} \left( e^{i \phi_{\nu, \mathrm{aJC}}} \hat{\nu}^{\dagger} \hat{\sigma}_{+}^{(q)} + e^{- i \phi_{\nu, \mathrm{aJC}}} \hat{\nu} \hat{\sigma}_{-}^{(q)} \right).
		\end{aligned}
	\end{align}
	We choose the pump phases $\phi_{\nu, s} = 0$ for real JC and aJC couplings.
	The quadratic pump amplitude controls the effective sideband rate,
	\begin{align}
		g_{\nu, s}^{(\mathrm{eff})} = \mathcal{C}_{\nu, s} \frac{\delta \varphi_{\nu, s} p_{2} \varphi_{q, \mathrm{zpf}}^{2}}{2 \hbar}, \qquad s \in \left\{ \mathrm{JC}, \mathrm{aJC} \right\},
	\end{align}
	where the dimensionless coefficient $\mathcal{C}_{\nu, s}$ includes the sideband matrix element between coupled target--cavity eigenstates and depends on the cavity participation and pump-phase convention.
	For weak longitudinal modulation, the first sideband rate is proportional to $\lvert g_{q \nu} \varepsilon_{\nu, s}^{(2)} / \omega_{d_{\nu, s}} \rvert$, with the cavity coupling contained in $\mathcal{C}_{\nu, s}$~\cite{Beaudoin2012p022305}.
	We use these effective sideband rates to calculate the order-resolved populations and the interference between the ordered outputs.
	
	The two blue-sideband resonances of a given cavity are separated by $2 \lvert \chi_{cq} \rvert$.
	For a red sideband, we place the cavity outside the interval between the two target resonances, $\lvert \omega_{\nu} - \omega_{q} \rvert > \lvert \chi_{cq} \rvert$, to obtain the same separation.
	A cavity between the two target resonances has a smaller red-sideband separation, which vanishes at $\omega_{\nu} = \omega_{q}$.
	To drive the first doublet in control state $r$ while suppressing the same transition in the other control state, we require the frequency hierarchy,
	\begin{align}
		\left\lvert g_{\nu, s}^{(\mathrm{eff})} \right\rvert \ll \left\lvert \delta_{\mathrm{off}} \right\rvert \simeq 2 \left\lvert \chi_{cq} \right\rvert,
	\end{align}
	where the detuning $\delta_{\mathrm{off}}$ measures the frequency difference between the pump and the same sideband in control state $1-r$.
	For control state $1-r$, the detuning bounds the transition probability in an isolated doublet during a square sideband pulse,
	\begin{align}
		P_{\mathrm{off}}^{(\nu,s)} \mathrel{\leq} \frac{4 G_{N}^{2}}{\delta_{\mathrm{off}}^{2} + 4 G_{N}^{2}},
	\end{align}
	where the exchange matrix element in the occupied doublet has magnitude $G_{N} = \sqrt{N} \lvert g_{\nu, s}^{(\mathrm{eff})} \rvert$.
	
	We implement the two-pass propagator by driving the mode-$a$ sideband in control state $\lvert 0 \rangle_{c}$ and the mode-$b$ sideband in control state $\lvert 1 \rangle_{c}$, then repeating both tones after the control flip.
	With simultaneous pulse starts, the elapsed time is $2 \max (\Delta t_{a}, \Delta t_{b})$ plus the flip duration.
	Our sequence requires phase locking between passes and compensation for the free evolution of the undriven mode, the phase accumulated after the shorter pulse ends, and the relative control phase acquired during the flip.
	
	To estimate the trade-off between pulse duration and unwanted excitation in circuit QED~\cite{Blais2021p025005,Sivak2019p054060}, we consider sideband rates $g_{\nu, s}^{(\mathrm{eff})} / (2 \pi)$ from $0.1$ to $0.5~\mathrm{MHz}$ at a conditional splitting $2 \lvert \chi_{cq} \rvert / (2 \pi) = 4~\mathrm{MHz}$.
	At a sideband rate of $0.5~\mathrm{MHz}$, the rate-to-splitting ratio is $1 / 8$ and the transition probability in the isolated first doublet for the other control state is at most $1 / 17 \simeq 5.88\%$ for a square pulse.
	At the same splitting, a rate of $0.20~\mathrm{MHz}$ keeps this probability below $1\%$ for any square-pulse duration.
	For a resonant square sideband pulse, we obtain the full-transfer time in the first doublet,
	\begin{align}
		\Delta t_{\nu, s}^{(\mathrm{full})} = \frac{\pi}{2 \left\lvert g_{\nu, s}^{(\mathrm{eff})} \right\rvert},
	\end{align}
	which ranges from $0.5$ to $2.5~\mu\mathrm{s}$ at these rates.
	
	At operating power, the two pumps induce Stark shifts in the target and cavity frequencies,
	\begin{align}
		\begin{aligned}
			\omega_{q}^{(r)} \rightarrow&~ \omega_{q}^{(r)} + \delta \omega_{q, \mathrm{Stark}}^{(r)}, \\
			\omega_{\nu} \rightarrow&~ \omega_{\nu} + \delta \omega_{\nu, \mathrm{Stark}},
		\end{aligned}
	\end{align}
	and an implementation requires calibrating both tones at these shifted resonances.
	We separate each tone and appreciable mixing product from unwanted transitions by more than the occupied-doublet rates and pulse bandwidths, because for either a red or a blue tone a mode separation near $2 \lvert \chi_{cq} \rvert$ can bring the same sideband of the other mode into resonance for the other control state.
	To suppress excitation of these unwanted transitions, we keep the sideband rates and pump amplitudes small compared with the target anharmonicity and the detunings from unwanted cavity and transmon transitions.
	Our closed-system calculation assumes these calibrations and separations and takes the detunings, phases, and sideband rates as fixed parameters.	
	
	\section{Trapped-ion proposal}
	\label{sec:Sec4}
	
	\begin{figure}
		\centering
		\includegraphics[scale=1]{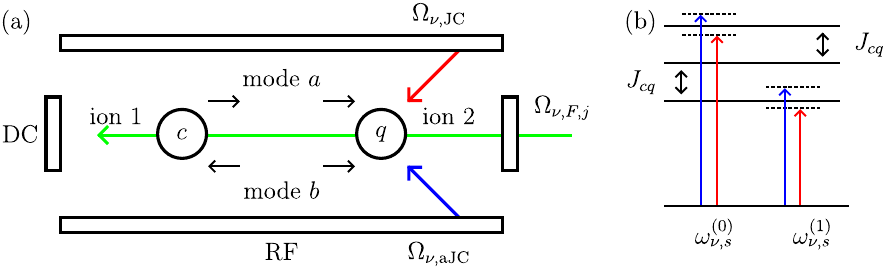}
		\caption{Trapped-ion proposal.
			(a)~Linear Paul trap with control ion $1$, target ion $2$, axial center-of-mass mode $a$, and stretch mode $b$.
			The red-sideband drive has Rabi frequency $\Omega_{\nu, \mathrm{JC}}$ and the blue-sideband drive has Rabi frequency $\Omega_{\nu, \mathrm{aJC}}$.
			The spin-dependent force in green couples both ions to the axial modes with tone amplitude $\Omega_{\nu, F, j}$ on ion $j$.
			(b)~The Ising coupling $J_{cq}$ shifts the target resonance to $\omega_{q}^{(0)} = \omega_{q} + J_{cq}$ in control state $0$ and $\omega_{q}^{(1)} = \omega_{q} - J_{cq}$ in control state $1$.
			For mode $\nu$ and control state $r$, the arrows mark the drive frequencies $\omega_{\nu, s}^{(r)}$ for the JC sideband in red and the aJC sideband in blue.}
		\label{fig:Fig3}
	\end{figure}
	
	Spin-dependent forces couple trapped-ion qubits through their collective motion~\cite{Molmer1999p1835,Sorensen2000p022311,Leibfried2003p412,Porras2004p207901,Kim2009p120502}.
	We propose shifting the target resonance during the sideband pulses with a longitudinal force whose sign on each ion depends on the eigenvalue of its Pauli $z$ operator.
	We encode the control qubit $c$ in ion $1$, the target qubit $q$ in ion $2$, and the boson modes $a$ and $b$ in two axial normal modes of the chain in Fig.~\ref{fig:Fig3}(a)~\cite{Wineland1998p259,Leibfried2003p281}.
	For equal ion masses, we identify mode $a$ with the center-of-mass mode and mode $b$ with the stretch mode~\cite{James1998p181,Leibfried2003p281}.
	Tones on the red and blue sidebands of ion $2$ then drive JC and aJC interactions on either axial mode.
	
	The driven two-ion Hamiltonian,
	\begin{align}
		\hat{H} \left( t \right) = \hat{H}_{0} + \hat{H}_{\mathrm{L}}^{(q)} \left( t \right) + \hat{H}_{\mathrm{F}} \left( t \right),
	\end{align}
	combines the free motion and spin energies with the target-ion laser interaction and the longitudinal force,
	\begin{align}
		\begin{aligned}
			\hat{H}_{0} =&~ \hbar \omega_{a} \hat{a}^{\dagger} \hat{a} + \hbar \omega_{b} \hat{b}^{\dagger} \hat{b} + \frac{1}{2} \hbar \omega_{c} \hat{\sigma}_{z}^{(c)} + \frac{1}{2} \hbar \omega_{q} \hat{\sigma}_{z}^{(q)}, \\
			\hat{H}_{\mathrm{L}}^{(q)} \left( t \right) =&~ \hbar \sum_{\nu, s} \Omega_{\nu, s} \cos \left( k_{\nu, s} \hat{x}_{q} - \omega_{\nu, s} t + \phi_{\nu, s} \right) \hat{\sigma}_{x}^{(q)}, \\
			\hat{H}_{\mathrm{F}} \left( t \right) =&~ \hbar \sum_{\nu, j} \Omega_{\nu, F, j} \cos \left( k_{\nu, F} \hat{x}_{j} - \omega_{\nu, F} t + \phi_{\nu, F, j} \right) \hat{\sigma}_{z}^{(j)},
		\end{aligned}
	\end{align}
	where each sideband tone has Rabi frequency $\Omega_{\nu, s}$, axial wave number $k_{\nu, s}$, drive frequency $\omega_{\nu, s}$, and phase $\phi_{\nu, s}$ for sideband $s$ of axial mode $\nu$.
	The force tones have amplitudes $\Omega_{\nu, F, j}$ and phases $\phi_{\nu, F, j}$ on each ion $j \in \{c, q\}$, with axial wave number $k_{\nu, F}$ and frequency $\omega_{\nu, F}$.
	We tune each sideband frequency $\omega_{\nu, s}$ near the red or blue sideband of the target ion and detune each force frequency $\omega_{\nu, F}$ slightly from its axial mode.
	
	For ions of mass $M$, we expand the axial displacement of ion $j$ in the two normal modes,
	\begin{align}
		\hat{x}_{j} = \sum_{\mu \in \left\{ a, b \right\}} b_{j \mu} x_{\mathrm{zpf}, \mu} \left( \hat{\mu} + \hat{\mu}^{\dagger} \right),
	\end{align}
	where the participation amplitude $b_{j \mu}$ measures the contribution of ion $j$ to mode $\mu$ and the zero-point length $x_{\mathrm{zpf}, \mu} = \sqrt{\hbar / (2 M \omega_{\mu})}$ converts the dimensionless mode quadrature to a displacement.
	In a harmonic axial trap two equal-mass ions have normal-mode frequencies and participation amplitudes,
	\begin{align}
		\begin{aligned}
			\omega_{b} =&~ \sqrt{3} \omega_{a}, \\
			b_{ca} =&~ b_{qa} = \frac{1}{\sqrt{2}}, \\
			b_{cb} =&~ - b_{qb} = \frac{1}{\sqrt{2}},
		\end{aligned}
	\end{align}
	for the center-of-mass mode $a$ and the stretch mode $b$~\cite{James1998p181}.
	A tone with axial wave vector $k_{\ell}$ couples to mode $\mu$ through the Lamb--Dicke parameter $\eta_{\mu, \ell, j} = k_{\ell} b_{j \mu} x_{\mathrm{zpf}, \mu}$, with $\ell = s$ for a sideband tone and $\ell = F$ for a force tone.
	
	We work in the Lamb--Dicke regime,
	\begin{align}
		\lvert \eta_{\mu, \ell, j} \rvert \sqrt{\left\langle \hat{\mu}^{\dagger} \hat{\mu} \right\rangle + 1} \ll 1,
	\end{align}
	and expand the driven phase to first order,
	\begin{align}
		\cos \left( k_{\ell} \hat{x}_{j} - \omega_{\ell} t + \phi_{\ell} \right) \simeq \cos \left( \omega_{\ell} t - \phi_{\ell} \right) + \sum_{\mu} \eta_{\mu, \ell, j} \left( \hat{\mu} + \hat{\mu}^{\dagger} \right) \sin \left( \omega_{\ell} t - \phi_{\ell} \right),
	\end{align}
	where, for the laser drive on the target, the zeroth-order term drives the carrier transition, which flips the spin at unchanged motional occupation, and the first-order term drives spin flips that add or remove one motional excitation~\cite{Wineland1998p259,Leibfried2003p281}.
	Resolving a motional sideband requires a spin--motion coupling small compared with the mode frequency,
	\begin{align}
		\lvert \eta_{\nu, s, q} \Omega_{\nu, s} \rvert \ll \omega_{\nu},
	\end{align}
	and we suppress excitation of the other mode by keeping the sideband rates small compared with the normal-mode splitting.
	For square sideband pulses, we also keep the bare sideband-drive Rabi frequency $\lvert \Omega_{\nu, s} \rvert$ small compared with the mode frequency to suppress the off-resonant carrier.
	
	For a target-ion tone near the sideband of mode $\nu$, we retain the first-order spin--motion interaction,
	\begin{align}
		\hat{H}_{\mathrm{L}, \nu s}^{(q)} \left( t \right) \simeq \hbar \eta_{\nu, s, q} \Omega_{\nu, s} \sin \left( \omega_{\nu, s} t - \phi_{\nu, s} \right) \left( \hat{\nu} + \hat{\nu}^{\dagger} \right) \left( \hat{\sigma}_{+}^{(q)} + \hat{\sigma}_{-}^{(q)} \right),
	\end{align}
	whose oscillating terms distinguish the two motional sidebands.
	In the interaction picture of the free Hamiltonian $\hat{H}_{0}$, the target-raising terms rotate at the difference and sum frequencies,
	\begin{align}
		\begin{aligned}
			\hat{\nu} \hat{\sigma}_{+}^{(q)} \rightarrow&~ e^{i \left( \omega_{q} - \omega_{\nu} \right) t} \hat{\nu} \hat{\sigma}_{+}^{(q)}, \\
			\hat{\nu}^{\dagger} \hat{\sigma}_{+}^{(q)} \rightarrow&~ e^{i \left( \omega_{q} + \omega_{\nu} \right) t} \hat{\nu}^{\dagger} \hat{\sigma}_{+}^{(q)},
		\end{aligned}
	\end{align}
	and their Hermitian adjoints acquire the opposite phases.
	In this interaction picture, the difference-frequency drive selects the JC exchange and the sum-frequency drive selects the aJC pair transition,
	\begin{align}
		\begin{aligned}
			\hat{H}_{\mathrm{JC}, I}^{(q\nu)} =&~ \hbar \lambda_{\nu, \mathrm{JC}}^{(\mathrm{eff})} \left( e^{i \phi_{\nu, \mathrm{JC}}^{(\mathrm{eff})}} \hat{\nu} \hat{\sigma}_{+}^{(q)} + e^{- i \phi_{\nu, \mathrm{JC}}^{(\mathrm{eff})}} \hat{\nu}^{\dagger} \hat{\sigma}_{-}^{(q)} \right), \\
			\hat{H}_{\mathrm{aJC}, I}^{(q\nu)} =&~ \hbar \lambda_{\nu, \mathrm{aJC}}^{(\mathrm{eff})} \left( e^{i \phi_{\nu, \mathrm{aJC}}^{(\mathrm{eff})}} \hat{\nu}^{\dagger} \hat{\sigma}_{+}^{(q)} + e^{- i \phi_{\nu, \mathrm{aJC}}^{(\mathrm{eff})}} \hat{\nu} \hat{\sigma}_{-}^{(q)} \right),
		\end{aligned}
	\end{align}
	where the sine in the laser interaction shifts the effective sideband phase to $\phi_{\nu, s}^{(\mathrm{eff})} = \phi_{\nu, s} + \pi / 2$.
	The first-order spin--motion matrix element determines the effective sideband rate,
	\begin{align}
		\lambda_{\nu, s}^{(\mathrm{eff})} = \frac{1}{2} \eta_{\nu, s, q} \Omega_{\nu, s}, \qquad s \in \left\{ \mathrm{JC}, \mathrm{aJC} \right\},
	\end{align}
	up to phase conventions and Clebsch--Gordan or Raman matrix-element factors.
	Choosing $\phi_{\nu, s}^{(\mathrm{eff})} = 0$ makes both sideband couplings real in the two-pass evolution.
	
	The longitudinal force couples both spin $z$ components to each axial mode $\nu$ through the near-resonant interaction,
	\begin{align}
		\hat{H}_{F, \nu} \left( t \right) \simeq \hbar \left[ f_{\nu, c} \hat{\sigma}_{z}^{(c)} + f_{\nu, q} \hat{\sigma}_{z}^{(q)} \right] \hat{\nu} e^{- i \delta_{\nu, F} t} + \hbar \left[ f_{\nu, c}^{\ast} \hat{\sigma}_{z}^{(c)} + f_{\nu, q}^{\ast} \hat{\sigma}_{z}^{(q)} \right] \hat{\nu}^{\dagger} e^{i \delta_{\nu, F} t},
	\end{align}
	with force detuning and complex amplitude
	\begin{align}
		\begin{aligned}
			\delta_{\nu, F} =&~ \omega_{\nu} - \omega_{\nu, F}, \\
			f_{\nu, j} =&~ - \frac{i}{2} \eta_{\nu, F, j} \Omega_{\nu, F, j} e^{- i \phi_{\nu, F, j}}.
		\end{aligned}
	\end{align}
	The phase of the force amplitude comes from the slowly varying product of the rotating annihilation operator $\hat{\nu} e^{- i \omega_{\nu} t}$ and the positive-frequency factor $e^{i (\omega_{\nu, F} t - \phi_{\nu, F, j})} / (2 i)$ in the force tone.
	We keep the force off resonance by choosing the force amplitudes much smaller than the detuning,
	\begin{align}
		\left\lvert f_{\nu, j} \right\rvert \ll \left\lvert \delta_{\nu, F} \right\rvert,
	\end{align}
	which limits excitation of the motion to small displacements.
	
	The force displaces each axial mode by a spin-dependent amplitude,
	\begin{align}
		\alpha_{\nu} \left( t \right) = \frac{1 - e^{i \delta_{\nu, F} t}}{\delta_{\nu, F}} \left( f_{\nu, c}^{\ast} \hat{\sigma}_{z}^{(c)} + f_{\nu, q}^{\ast} \hat{\sigma}_{z}^{(q)} \right),
	\end{align}
	and the commutator of the force Hamiltonian at different times produces a spin--spin phase through the second term in the Magnus expansion~\cite{Sorensen2000p022311}.
	When the force alone acts for a duration $T$ satisfying the phase-space closure condition,
	\begin{align}
		\delta_{\nu, F} T \in 2 \pi \mathbb{Z},
	\end{align}
	each displacement amplitude $\alpha_{\nu} (T)$ returns to zero, and the signed area enclosed by each spin-dependent trajectory in phase space determines its geometric phase~\cite{Leibfried2003p412}.
	After subtracting a scalar energy shift, we obtain the effective spin Hamiltonian,
	\begin{align}
		\hat{H}_{F}^{(\mathrm{eff})} = \frac{1}{2} \hbar J_{cq} \hat{\sigma}_{z}^{(c)} \hat{\sigma}_{z}^{(q)},
	\end{align}
	with an Ising coupling determined by the complex force amplitudes on the two ions~\cite{Porras2004p207901,Kim2009p120502},
	\begin{align}
		J_{cq} = - 4 \sum_{\nu} \frac{\operatorname{Re} \left[ f_{\nu, c} f_{\nu, q}^{\ast} \right]}{\delta_{\nu, F}}.
	\end{align}
	For equal-mass ions, the stretch-mode amplitudes have opposite signs, $b_{cb} b_{qb} < 0$, and the relative force phases and detuning signs determine whether the center-of-mass and stretch contributions add or partially cancel.
	
	For force amplitudes of comparable magnitude $f$ and detunings of comparable magnitude $\delta_{F}$, the second-order Ising coupling scales as $f^{2} / \delta_{F}$ when the mode contributions add.
	To resolve the conditional shift during a sideband pulse and average over fast force oscillations, we require the hierarchy,
	\begin{align}
		\sqrt{N}\, \left\lvert \lambda_{\nu, s}^{(\mathrm{eff})} \right\rvert \ll \left\lvert J_{cq} \right\rvert \ll f \ll \delta_{F},
	\end{align}
	where the excitation index $N$ labels an occupied sideband doublet.
	For each populated motional number $m_{\nu}$, we also require $\sqrt{m_{\nu} + 1}\, (\lvert f_{\nu, c} \rvert + \lvert f_{\nu, q} \rvert) / \lvert \delta_{\nu, F} \rvert \ll 1$ to keep the force-induced admixture of adjacent number states small.
	Including the second-order Ising shift, the effective target Hamiltonian,
	\begin{align}
		\hat{H}_{q}^{(\mathrm{eff})} = \frac{1}{2} \hbar \left( \omega_{q} + J_{cq} \hat{\sigma}_{z}^{(c)} \right) \hat{\sigma}_{z}^{(q)},
	\end{align}
	separates the target resonances in Fig.~\ref{fig:Fig3}(b) for the two control states,
	\begin{align}
		\begin{aligned}
			\omega_{q}^{(0)} =&~ \omega_{q} + J_{cq}, \\
			\omega_{q}^{(1)} =&~ \omega_{q} - J_{cq},
		\end{aligned}
	\end{align}
	by the Ising splitting $2 \lvert J_{cq} \rvert$.
	
	For mode $\nu$ and control state $r \in \{0, 1\}$, we address the red and blue sidebands at the difference and sum frequencies,
	\begin{align}
		\begin{aligned}
			\omega_{\nu, \mathrm{JC}}^{(r)} \simeq&~ \omega_{q}^{(r)} - \omega_{\nu}, \\
			\omega_{\nu, \mathrm{aJC}}^{(r)} \simeq&~ \omega_{q}^{(r)} + \omega_{\nu},
		\end{aligned}
	\end{align}
	with a detuning from the same sideband in control state $1-r$,
	\begin{align}
		\delta_{\mathrm{off}} \simeq \omega_{q}^{(r)} - \omega_{q}^{(1-r)} = \pm 2 J_{cq},
	\end{align}
	whose magnitude must exceed the occupied-doublet exchange rate $\sqrt{N} \lvert \lambda_{\nu, s}^{(\mathrm{eff})} \rvert$ to select one control state by frequency.
	When a square sideband pulse is resonant for control state $r$, the transition probability in an isolated doublet for control state $1-r$ satisfies the bound,
	\begin{align}
		P_{\mathrm{off}}^{(\nu,s)} \mathrel{\leq} \frac{N \left\lvert \lambda_{\nu, s}^{(\mathrm{eff})} \right\rvert^{2}}{J_{cq}^{2} + N \left\lvert \lambda_{\nu, s}^{(\mathrm{eff})} \right\rvert^{2}},
	\end{align}
	for the ideal Ising splitting $2 \lvert J_{cq} \rvert$ and occupied-doublet exchange rate $\sqrt{N} \lvert \lambda_{\nu, s}^{(\mathrm{eff})} \rvert$.
	
	In each pass, the mode-$a$ sideband is resonant for control state $0$ and the mode-$b$ sideband for control state $1$.
	To implement the two-pass propagator, the joint ion evolution $\hat{U}_{\mathrm{ion}}$ through both passes and the control flip must reproduce the ordered target--mode propagators,
	\begin{align}
		\begin{aligned}
			{}_{c} \left\langle 1 \right\rvert \hat{U}_{\mathrm{ion}} \left\lvert 0 \right\rangle_{c} =&~ \hat{U}_{qb} \left( \Delta t_{b} \right) \hat{U}_{qa} \left( \Delta t_{a} \right), \\
			{}_{c} \left\langle 0 \right\rvert \hat{U}_{\mathrm{ion}} \left\lvert 1 \right\rangle_{c} =&~ \hat{U}_{qa} \left( \Delta t_{a} \right) \hat{U}_{qb} \left( \Delta t_{b} \right),
		\end{aligned}
	\end{align}
	in the common rotating frame after compensation of the relative control phase.
	
	Because the same axial modes mediate the conditional frequency shift and the target--mode exchange, we sustain the force during the sideband pulses in each pass.
	A separate force pulse would imprint a conditional phase and leave the target transition frequency the same for both control states during the subsequent sideband pulse.
	For a square force pulse acting alone, the closure condition
	\begin{align}
		\delta_{\nu, F} \max \left( \Delta t_{a}, \Delta t_{b} \right) \in 2 \pi \mathbb{Z}
	\end{align}
	cancels the displacement of mode $\nu$.
	Two force pulses of opposite sign with finite rise and fall times can also cancel the net displacement of a harmonic mode~\cite{GarciaHerrera2023p123045}.
	During a sideband pulse the target spin can change, and the force-only condition no longer establishes closure.
	For our sequence, the joint force and sideband evolution must close both force-induced displacements at the end of each pass.
	A test of our ion sequence must verify both ordered propagators and their relative control phase under simultaneous force and sideband driving.
	
	For axial frequencies in the megahertz range, we consider an Ising shift $\lvert J_{cq} \rvert / (2 \pi) = 5~\mathrm{kHz}$ and a sideband rate $\lambda_{\nu, s}^{(\mathrm{eff})} / (2 \pi) = 0.5~\mathrm{kHz}$, consistent with operating scales for resolved sidebands and spin-dependent forces~\cite{Wineland1998p259,Leibfried2003p281,Kim2009p120502}.
	The ratio of the first-doublet exchange rate to the conditional splitting is $0.05$, and the transition probability in the isolated first doublet for the off-resonant control state is at most $1 / 101 \simeq 0.99\%$.
	On resonance, full transfer in the first doublet takes $500~\mu\mathrm{s}$ on either mode, and the two passes take $1~\mathrm{ms}$ plus the control-flip duration.
	Realizing that splitting also requires force amplitudes and detunings compatible with weak motional excitation during each sideband pulse.
	For comparison, a single trapped ion maintained coherence between its two lowest axial number states for at least $200~\mathrm{ms}$, with a measured axial heating rate of $1.1~\mathrm{s}^{- 1}$~\cite{Ballance2016p060504}.
	Using twice the single-ion heating rate for the two-ion chain, $2.2~\mathrm{s}^{- 1}$, we estimate an increase of $2.2 \times 10^{- 3}$ in the mean center-of-mass occupation over the two passes.
	
	Resolved-sideband addressing suppresses carrier excitation, and sideband rates below the center-of-mass--stretch splitting limit excitation of the other mode.
	Motional dephasing and cross-talk between the force and sideband tones can reduce coherence between the two causal orders.
	
	\section{Causal-order signatures}
	\label{sec:Sec5}
	
	We compare the three control readouts for an excited target and two empty modes in each of the four interaction classes.
	With one excitation shared between the modes, we use two resonant aJC pulses to examine which readout reveals coherence between the two joint number states.
	Measuring the control in the computational basis resolves the populations for each order, tracing over the balanced control averages them, and measuring it in a superposition basis probes the causal-order overlap amplitude.
	
	We use the circuit-QED effective Hamiltonian and quote the dispersive shift, sideband rates, and residual detunings in ordinary frequency units by dividing their angular frequencies by $2 \pi$.
	We choose a dispersive shift of $2.0~\mathrm{MHz}$ and sideband rates between $0.18$ and $0.32~\mathrm{MHz}$, or $4.5$ to $8.0\%$ of the $4.0~\mathrm{MHz}$ conditional splitting, for which resonant full transfer in the first doublet takes between $0.78~\mu\mathrm{s}$ and $1.39~\mu\mathrm{s}$.
	For a pump resonant with one control state, the upper bound on the transition probability in the isolated first doublet for the other control state rises from $0.80\%$ at the lowest rate to $2.50\%$ at the highest.
	We use the compensated phases in the common rotating frame, where the residual detuning multiplies $\hbar \hat{\sigma}_{z}^{(q)} / 2$.
	
	For mode $a$ in control state $0$, we choose a JC rate of $0.32~\mathrm{MHz}$ at zero detuning and an aJC rate of $0.28~\mathrm{MHz}$ at a detuning of $0.03~\mathrm{MHz}$.
	For mode $b$ in control state $1$, we choose a JC rate of $0.22~\mathrm{MHz}$ at a detuning of $- 0.02~\mathrm{MHz}$ and an aJC rate of $0.18~\mathrm{MHz}$ at a detuning of $0.04~\mathrm{MHz}$.
	
	To compare the four interaction classes, we use the input state,
	\begin{align}
		\left\lvert \psi \left( 0 \right) \right\rangle = \frac{1}{\sqrt{2}} \left( \left\lvert 0 \right\rangle_{c} + \left\lvert 1 \right\rangle_{c} \right) \left\lvert e, 0, 0 \right\rangle_{q, a, b},
	\end{align}
	from which an initial JC interaction can emit into an empty cavity, while an initial aJC interaction leaves the state unchanged.
	We compare the two causal orders through the target excitation probability $P_{e}^{(q)}$ and the mean occupation $n_{\nu} = \langle \hat{\nu}^{\dagger} \hat{\nu} \rangle$ of each mode $\nu \in \{a, b\}$.
	
	In all four classes we vary the duration of each sideband pulse,
	\begin{align}
		\Delta t_{\nu} \left( \tau \right) = \tau \, \Delta t_{\nu, s}^{(\mathrm{full})},
	\end{align}
	where the dimensionless scale $\tau$ multiplies the resonant full-transfer time of the first doublet for the selected sideband $s$ of mode $\nu$.
	
	The computational-basis outcome of the control identifies the order for each measurement of the target or the modes.
	From the target excitation probabilities and mean mode occupations for each order, we calculate the differences,
	\begin{align}
		\Delta O \left( \tau \right) = O_{\mathcal{B}} \left( \tau \right) - O_{\bar{\mathcal{B}}} \left( \tau \right),
	\end{align}
	and their Euclidean norm,
	\begin{align}
		\mathcal{D} \left( \tau \right) = \sqrt{ \left[ \Delta P_{e}^{(q)} \left( \tau \right) \right]^{2} + \left[ \Delta n_{a} \left( \tau \right) \right]^{2} + \left[ \Delta n_{b} \left( \tau \right) \right]^{2}}.
	\end{align}
	For an initially empty mode $\nu$, a single square sideband pulse adds one excitation through JC emission from an excited target or aJC pair creation from a ground-state target with probability,
	\begin{align}
		T_{\nu} \left( \tau \right) = \frac{4 g_{\nu}^{2}}{\delta_{\nu}^{2} + 4 g_{\nu}^{2}} \sin^{2} \left[ \frac{\Delta t_{\nu} \left( \tau \right)}{2} \sqrt{\delta_{\nu}^{2} + 4 g_{\nu}^{2}} \right],
	\end{align}
	where $g_{\nu} = \lvert g_{\nu, s}^{(\mathrm{eff})} \rvert$ is the sideband rate and $\delta_{\nu} = \delta_{\nu, s}^{(r)}$ the residual detuning for the selected control state $r$.
	On resonance, scaling the pulse duration by the full-transfer time makes both transfer probabilities equal to $\sin^{2} (\pi \tau / 2)$ even when the couplings differ.
	Away from resonance, the transfer curves depend on the magnitude of the detuning-to-coupling ratio $\delta_{\nu} / g_{\nu}$.
	
	For JC--JC, mode $a$ receives an excitation with probability $T_{a}$ when it interacts first and with probability $(1 - T_{b})T_{a}$ when it interacts second, since emission into mode $b$ leaves the target in its ground state.
	The two orders have the same target excitation probability and opposite occupation differences $\Delta n_{a} = - \Delta n_{b} = T_{a} T_{b}$.
	In either mixed class, only the JC-first causal order allows the aJC pulse to re-excite the target while adding an excitation in the other mode, with joint probability $T_{a} T_{b}$.
	For JC--aJC the JC pulse acts on mode $a$, and the $a$-first minus $b$-first differences are $\Delta P_{e}^{(q)} = \Delta n_{b} = T_{a} T_{b}$ and $\Delta n_{a} = 0$.
	For aJC--JC the JC pulse acts on mode $b$, and the differences are $\Delta P_{e}^{(q)} = \Delta n_{a} = - T_{a} T_{b}$ and $\Delta n_{b} = 0$.
	For JC--JC and the two mixed classes, we obtain the Euclidean norm,
	\begin{align}
		\mathcal{D} \left( \tau \right) = \sqrt{2}\, T_{a} \left( \tau \right)T_{b} \left( \tau \right).
	\end{align}
	\begin{figure}
		\centering
		\includegraphics[scale=1]{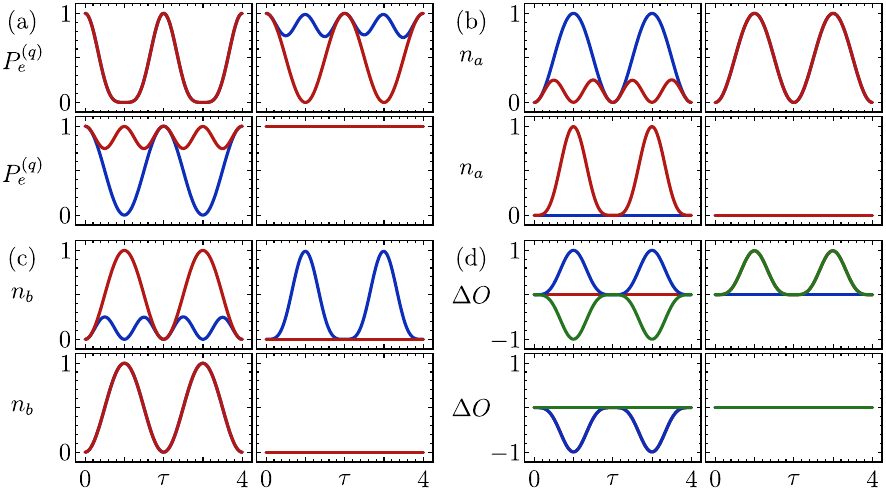}
		\caption{Computational-basis readout for a balanced control, an excited target, and two empty modes.
			The horizontal axis shows the pulse duration in units of the resonant full-transfer time.
			(a)~Target excitation probability $P_{e, \mu}^{(q)} (\tau)$.
			(b)~Mean occupation $n_{a, \mu} (\tau)$ of mode $a$.
			(c)~Mean occupation $n_{b, \mu} (\tau)$ of mode $b$.
			Blue curves correspond to the $a$-first order $\mu = \mathcal{B}$ and red curves to the $b$-first order $\mu = \bar{\mathcal{B}}$.
			(d)~Differences $\Delta O (\tau)$ between orders for target excitation in red, mode $a$ occupation in blue, and mode $b$ occupation in green.
			From left to right, each array shows JC--JC and JC--aJC in the upper row and aJC--JC and aJC--aJC in the lower row.}
		\label{fig:Fig4}
	\end{figure}
	
	In Fig.~\ref{fig:Fig4}(d), we identify which populations change when we reverse the order.
	For JC--JC, reversing the order redistributes the excitation between the modes while preserving the target excitation probability, as seen in Fig.~\ref{fig:Fig4}(a) -- Fig.~\ref{fig:Fig4}(c).
	The two mean occupations exchange values under order reversal only when $T_{a} = T_{b}$.
	In the mixed classes, the target excitation and the occupation of the mode driven on the blue sideband change together.
	For aJC--aJC, both pulses leave the excited target and the two empty modes unchanged, and all three population differences vanish.
	
	\begin{figure}
		\centering
		\includegraphics[scale=1]{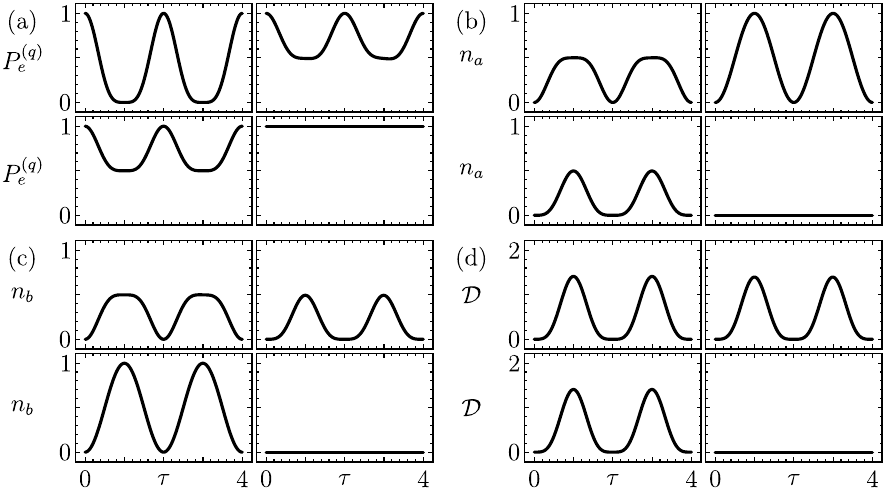}
		\caption{Populations for an initially excited target and two empty modes after tracing over a balanced control.
			The horizontal axis shows the pulse duration in units of the resonant full-transfer time.
			(a)~Mean target excitation probability $P_{e, \mathrm{tr}}^{(q)} (\tau)$.
			(b)~Mean occupation $n_{a, \mathrm{tr}} (\tau)$ of mode $a$.
			(c)~Mean occupation $n_{b, \mathrm{tr}} (\tau)$ of mode $b$.
			(d)~Euclidean norm $\mathcal{D} (\tau)$ of the three population differences between orders before averaging.
			From left to right, each array shows JC--JC and JC--aJC in the upper row and aJC--JC and aJC--aJC in the lower row.}
		\label{fig:Fig5}
	\end{figure}
	
	After tracing over the balanced control, each population in Fig.~\ref{fig:Fig5}(a) -- Fig.~\ref{fig:Fig5}(c) equals the arithmetic mean of its two order-resolved values in Fig.~\ref{fig:Fig4}(a) -- Fig.~\ref{fig:Fig4}(c).
	For JC--JC, we obtain $n_{\nu, \mathrm{tr}} = T_{\nu} - T_{a} T_{b} / 2$ since each mode interacts second in one of the two orders.
	At $\tau = 1$, mode $a$ receives the excitation with probability $1$ when it interacts first and approximately $0.002$ when it interacts second.
	Averaging over the two orders, we obtain mean occupations of $0.501$ in mode $a$ and $0.499$ in mode $b$.
	In either mixed class, the mean occupation of the JC mode equals its single-pulse probability, while that of the aJC mode is $T_{a} T_{b} / 2$ since only the JC-first order allows pair creation.
	We calculate the norm in Fig.~\ref{fig:Fig5}(d) from the population differences before averaging.
	At $\tau = 1$, we obtain $1.411294$ for JC--JC, $1.396837$ for JC--aJC, $1.407248$ for aJC--JC, and zero for aJC--aJC.
	
	\begin{figure}
		\centering
		\includegraphics[scale=1]{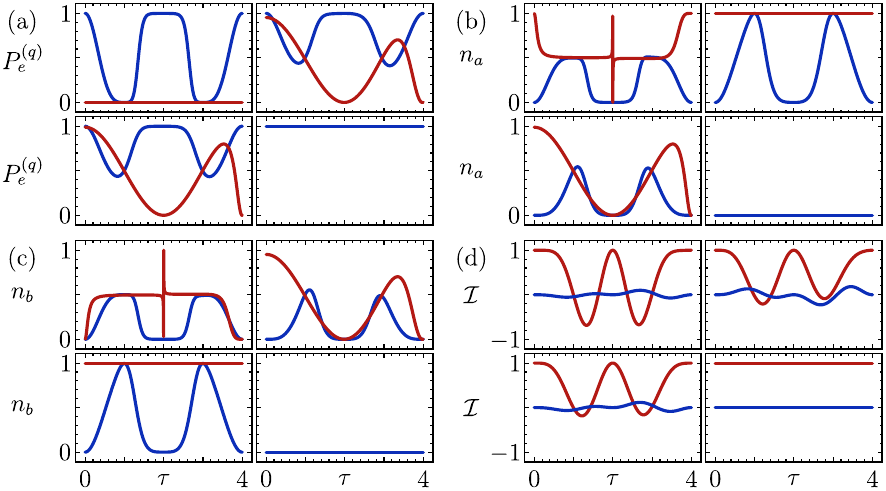}
		\caption{Interference readout for a balanced control, an excited target, and two empty modes.
			We project the control onto $\lvert \pm \rangle_{c}$ at $\varphi = 0$.
			The horizontal axis shows the pulse duration in units of the resonant full-transfer time.
			(a)~Conditional target excitation probability $P_{e, \pm}^{(q)} (\tau)$.
			(b)~Conditional mean occupation $n_{a, \pm} (\tau)$ of mode $a$.
			(c)~Conditional mean occupation $n_{b, \pm} (\tau)$ of mode $b$.
			Blue curves correspond to the $+$ outcome and red curves to the $-$ outcome.
			We omit conditional populations for outcome probabilities below $10^{-12}$.
			(d)~Causal-order overlap amplitude $\mathcal{I}_{\mathcal{B}, \bar{\mathcal{B}}} (\tau)$ with real part in red and imaginary part in blue.
			From left to right, each array shows JC--JC and JC--aJC in the upper row and aJC--JC and aJC--aJC in the lower row.}
		\label{fig:Fig6}
	\end{figure}
	
	Measuring the control in the superposition basis recombines the two causal orders.
	For our balanced control at $\varphi = 0$, the difference $p_{+} (\tau) - p_{-} (\tau)$ measures the real part of the causal-order overlap amplitude $\mathcal{I}_{\mathcal{B}, \bar{\mathcal{B}}} (\tau)$ in Fig.~\ref{fig:Fig6}(d).
	Changing the analysis phase to $\varphi = \pi / 2$ measures the imaginary part of the same overlap.
	
	At $\varphi = 0$, the contributions to $\lvert e, 0, 0 \rangle$ cancel for the $-$ outcome because the same product of single-pulse amplitudes multiplies this state in both orders.
	For JC--JC, the target then ends in its ground state and the two mean mode occupations add to one.
	The probability of the $-$ outcome falls to $p_{-} \simeq 1.05 \times 10^{- 5}$ at $\tau = 2$.
	Near this pulse duration, conditioning on the rare $-$ outcome produces sharp variations in the mean mode occupations in Fig.~\ref{fig:Fig6}(b) -- Fig.~\ref{fig:Fig6}(c), while the occupations after tracing over the control vary smoothly.
	Off-resonant excitation or a small error in the relative control phase could make these sharp variations difficult to resolve experimentally.
	
	In both mixed classes, the $-$ outcome at $\varphi = 0$ selects one excitation in the JC mode.
	The aJC pulse adds an excitation to the other mode only when it re-excites the target.
	In Fig.~\ref{fig:Fig6}(a) -- Fig.~\ref{fig:Fig6}(c), we find $n_{a, -} = 1$ and $n_{b, -} = P_{e, -}^{(q)}$ for JC--aJC, and $n_{b, -} = 1$ and $n_{a, -} = P_{e, -}^{(q)}$ for aJC--JC.
	For aJC--aJC, both causal orders leave $\lvert e,0,0\rangle$ unchanged, with unit overlap $\mathcal{I}_{\mathcal{B}, \bar{\mathcal{B}}} (\tau) = 1$.
	At $\varphi = 0$, only the $+$ outcome occurs throughout the scan, with target excitation probability $P_{e, +}^{(q)} (\tau) = 1$ and mean mode occupations $n_{a, +} (\tau) = n_{b, +} (\tau) = 0$.
	For this unit overlap, the predicted plus outcome probability varies from zero to one with the analysis phase even though both orders produce the same state, which shows that unit visibility alone does not establish that reversing the order changes the output.
	
	We now share one excitation between the modes and compare the three readouts for two aJC pulses.
	We keep the balanced control with $\phi = 0$ and choose the target--mode input,
	\begin{align}
		\left\lvert \psi_{0} \right\rangle_{q, a, b} = \frac{1}{\sqrt{2}} \left\lvert e \right\rangle_{q} \left( \left\lvert 1, 0 \right\rangle_{a, b} + e^{i \gamma} \left\lvert 0, 1 \right\rangle_{a, b} \right),
	\end{align}
	where $\gamma$ is the relative phase between the two joint number states.
	In circuit QED, we can prepare this superposition with a balanced beam-splitter interaction between the two cavities~\cite{Burkhart2021p030321}.
	For the initial cavity state $\lvert 0, 1 \rangle_{a, b}$, a resonant pulse leaves the excitation in mode $b$ with amplitude $1 / \sqrt{2}$ and transfers it to mode $a$ with amplitude $- i e^{i \phi_{ab}} / \sqrt{2}$, where the pump controls the phase $\phi_{ab}$ of the coupling multiplying $\hat{a}^{\dagger} \hat{b}$~\cite{Chapman2023p020355}.
	We choose the coupling phase $\phi_{ab} = \pi / 2 - \gamma$ and compensate for the relative phase accumulated during qubit preparation.
	
	With the beam-splitter drive off, we apply two resonant blue-sideband pulses with zero pump phases and full transfer at $\tau = 1$.
	Each aJC pulse exchanges $\lvert e, 1 \rangle_{q, \nu}$ and $\lvert g, 0 \rangle_{q, \nu}$ with amplitude $- i$ and leaves $\lvert e, 0 \rangle_{q, \nu}$ unchanged.
	In the component where the occupied mode interacts first, the first pulse annihilates a pair and the second re-excites the target while adding one excitation to the other mode.
	In the component where the empty mode interacts first, only the second pulse acts, leaving the target in its ground state and both modes empty.
	The two ordered target--mode states,
	\begin{align}
		\begin{aligned}
			\left\lvert \psi_{\mathcal{B}} \right\rangle_{q, a, b} =&~ - \frac{1}{\sqrt{2}} \left( \left\lvert e, 0, 1 \right\rangle_{q, a, b} + i e^{i \gamma} \left\lvert g, 0, 0 \right\rangle_{q, a, b} \right), \\
			\left\lvert \psi_{\bar{\mathcal{B}}} \right\rangle_{q, a, b} =&~ - \frac{1}{\sqrt{2}} \left( e^{i \gamma} \left\lvert e, 1, 0 \right\rangle_{q, a, b} + i \left\lvert g, 0, 0 \right\rangle_{q, a, b} \right),
		\end{aligned}
	\end{align}
	have target excitation probability $1 / 2$ and mean occupation $1 / 2$ in the last mode to interact, while the other mode is empty.
	We obtain the population differences $\Delta P_{e}^{(q)} = 0$, $\Delta n_{a} = - 1 / 2$ and $\Delta n_{b} = 1 / 2$.
	Their norm increases from zero for two empty modes to $\mathcal{D} (1) = 1 / \sqrt{2}$ for one shared excitation.
	Tracing over the control averages the mean occupations to $1 / 4$ in each mode.
	In each order, one joint number state leaves the target excited and the other leaves it in the ground state, which makes all three populations independent of $\gamma$.
	For the equal mixture of the two joint number states, we obtain the same populations and the same norm.
	
	When the target ends in its excited state, the occupied mode identifies which interaction acted last.
	The two mode states are then orthogonal and only the amplitudes for the target to end in its ground state with both modes empty contribute to the causal-order overlap amplitude,
	\begin{align}
		\mathcal{I}_{\mathcal{B}, \bar{\mathcal{B}}} = \frac{1}{2} e^{i \gamma},
	\end{align}
	which carries the relative phase between the two joint number states.
	
	Projecting the control onto the superposition states $\lvert \pm_{\varphi} \rangle_{c}$ at analysis phase $\varphi$, we obtain the outcome probabilities,
	\begin{align}
		p_{\pm_{\varphi}} = \frac{1}{2} \pm \frac{1}{4} \cos \left( \gamma - \varphi \right).
	\end{align}
	For either joint number state alone, the ordered outputs are orthogonal.
	Both outcomes are then equally probable at every analysis phase for each number state and for their mixture.
	
	\begin{figure}[!htbp]
		\centering
		\includegraphics[scale=1]{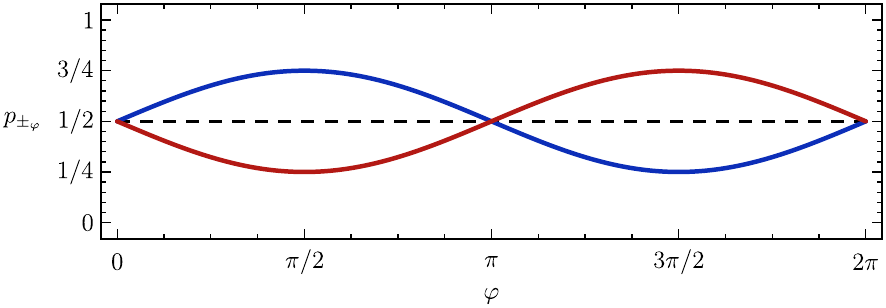}
		\caption{Outcome probabilities for a balanced control, an excited target, and two resonant aJC pulses with zero pump phases and full transfer.
			Blue and red curves show the plus and minus probabilities against the analysis phase $\varphi$ for one shared excitation with relative phase $\gamma = \pi / 2$.
			The dashed black line shows both probabilities for the equal mixture of $\lvert 1, 0 \rangle$ and $\lvert 0, 1 \rangle$.}
		\label{fig:Fig7}
	\end{figure}
	
	At analysis phase $\varphi = \pi / 2$, we can test for coherence even when we do not know the initial mode occupations.
	For each resonant aJC pulse with zero pump phase, the diagonal amplitudes are real and the transition amplitudes are purely imaginary.
	Starting from the excited target, an even number of spin flips leaves it excited with real amplitudes, while an odd number leaves it in its ground state with purely imaginary amplitudes.
	The overlap of the two ordered outputs is then real for every joint number state.
	The difference between the two outcome probabilities then measures the imaginary part of the overlap and vanishes by linearity for every mixture of joint number states.
	For the superposition with $\gamma = \pi / 2$ in Fig.~\ref{fig:Fig7}, both outcomes are equally probable at $\varphi = 0$.
	At $\varphi = \pi / 2$, the plus and minus outcome probabilities are $3 / 4$ and $1 / 4$.
	This imbalance witnesses coherence between joint number states of the input modes.
	The unit overlap for an excited target qubit and two empty modes provides a reference for the analysis phase.
	Residual detunings could produce an imbalance even for a single joint number state and complicate the detection of coherence.
	
	\section{Conclusion}
	\label{sec:Sec6}
	
	We showed how a control qubit can shift the target qubit frequency to place the interactions of the target with two independent boson modes in indefinite causal order.
	Each control state brings the drive for a different boson mode into resonance.
	With the control qubit in superposition, we apply both drives, flip the control, and repeat.
	In circuit QED, dispersive coupling between the control and target qubits supplies the shift and flux-pumped three-wave mixing provides the qubit--boson interactions.
	In trapped ions, a spin-dependent force sustains the shift during the sideband pulses.
	
	For square sideband pulses, we found a sufficient detuning to keep the unwanted transition probability in an isolated doublet below a chosen threshold.
	In circuit QED, we need to lock the phases between passes and calibrate both pumps at their combined operating powers.
	In trapped ions, we need to cancel the force-induced displacement of each motional mode at the end of each pass and track the relative control-qubit phase through both passes.
	For an excited target qubit and two empty boson modes, reversing the order of two Jaynes--Cummings interactions redistributes the excitation between the modes.
	With one interaction of each type, only Jaynes--Cummings emission into the first mode allows the anti--Jaynes--Cummings interaction to re-excite the target and add a boson excitation to the second mode.
	In both cases, the Euclidean norm of the changes in target excitation probability and mean mode occupations equals the square root of two times the product of the two single-pulse probabilities for adding a boson excitation.
	Two anti--Jaynes--Cummings pulses leave this input unchanged in either order.
	With the target qubit excited and both pulses resonant, every mixture of joint number states produces equally probable control outcomes when we probe the imaginary part of the causal-order overlap amplitude.
	One excitation shared coherently between the boson modes can then favor one outcome.
	
	By preparing and measuring the control qubit, we can tune the relative weight and phase of the two ordered outputs to prepare conditional states of the target qubit and the boson modes.
	We can also detect coherence between joint number states of the input modes by measuring the control qubit alone.
	We conjecture that extending our spectral protocol to $N$ boson modes and a control register capable of coherently selecting all interaction orders could allow us to realize a full quantum $N$-switch on either platform and explore whether indefinite causal order offers an advantage in quantum information processing.
	
	
	\section*{Acknowledgements}
	B.~M.~R.~L. thanks Jacinta Alderete Galan for providing daycare support throughout this work.
	He also acknowledges the support and hospitality of the Department of Physics and Astronomy at the University of New Mexico during his appointment as an affiliate visiting colleague.
	L.~M.~P. thanks Tim J. Bartley for supporting the research of this project.
	
	\section*{Funding}
	This work received no funding.
	
	\section*{Data Availability Statement}
	The data that support the findings of this study are available from the corresponding author upon reasonable request.
	
	\section*{Disclosures}
	The authors declare no conflicts of interest.
	
	\section*{Tool and Computational Resource}
	Claude Science with the OpenAlex API was used for literature searches.
	OpenAI GPT-6 Sol and Claude Opus 5.5 were used as adversarial reviewers to improve the clarity of our exposition and our use of language.
	We take full responsibility for the accuracy, integrity, and attribution of the final work.
	
	
%
	
\end{document}